\pdfoutput=1
\documentclass[a4paper,12pt]{article}
\usepackage[margin=2.3cm]{geometry}
\usepackage{amsmath,amssymb,mathtools}
\usepackage{booktabs,tabularx,multirow,caption}
\usepackage{graphicx}
\graphicspath{{./}{Adjoint_IHO/}{../Defectless_Cosmology/Adjoint_IHO/}}
\usepackage[dvipsnames]{xcolor}
\usepackage{tikz}
\usepackage{cite}
\usepackage[colorlinks=true,linkcolor=blue,citecolor=blue,urlcolor=blue]{hyperref}
\usepackage{enumitem}
\usepackage{microtype}
\usepackage[section]{placeins}
\usepackage{comment}
\usepackage[title,titletoc]{appendix}
\setlist{itemsep=2pt,topsep=3pt}
\newcommand{\Tr}{\mathrm{Tr}\,}
\newcommand{\NN}{N_{\!s}}
\numberwithin{equation}{section}
\allowdisplaybreaks
\AddToHookNext{shipout/foreground}{%
    \begin{tikzpicture}[remember picture,overlay]
        \node[anchor=north east, inner sep=0pt]
        at ([xshift=-2.3cm,yshift=-1.5cm]current page.north east)
        {\small IPPP/26/102};
    \end{tikzpicture}%
}
\title{\textbf{Infinite Heat Order and Topological Defects}\\[6pt]}
\author{Giulia Muco$^{a}$, Francesco Sannino$^{a,b,c}$, Jessica Turner$^{c}$\\[6pt]
{\footnotesize $^a$ Quantum Theory Center ($\hslash$QTC) \& D-IAS, University of Southern Denmark, Odense, Denmark}\\
{\footnotesize $^b$ Dipartimento di Fisica ``E. Pancini'', Universit\`a di Napoli Federico II \& INFN Napoli, Italy}\\
{\footnotesize $^c$ Institute for Particle Physics Phenomenology, Durham University, Durham DH1 3LE, United Kingdom}}
\date{}

\begin{document}
\maketitle

\begin{abstract}
\noindent A symmetry can remain broken at arbitrarily high temperature in completely asymptotically free gauge theories. This infinite heat order arises when the scalar that orders is coupled through a negative quartic portal to a much larger sector, the heat sink, which stays symmetric and whose entropy gain outweighs the cost of the order. We show that the order can be realised by a real adjoint scalar of $SU(N_1)$ with a finite number of degrees of freedom, for two different heat sinks. We then show that topological defects emerge in the ordered phase: monopoles for every $N_1$, domain walls for odd $N_1$, and Alice strings for even $N_1$ when the $\mathbb Z_2$ symmetry of the adjoint is gauged. They exist at arbitrarily high temperature $T$ and become heavier as it rises: the monopole mass grows as $T\sqrt{\ln(T/\Lambda)}$, the string tension as $T^2$ and the wall tension as $T^3/\sqrt{\ln(T/\Lambda)}$, where $\Lambda$ is the dynamical scale of the $SU(N_1)$ gauge group. We also show that the radius of a monopole or of a string and the thickness of a wall decrease as $\sqrt{\ln(T/\Lambda)}/T$.
\end{abstract}

\newpage
\setcounter{tocdepth}{2}
{\small\setlength{\parskip}{0pt}\tableofcontents}

\newpage
\section{Introduction}\label{sec:intro}
Can \emph{infinite heat order}, the persistence of spontaneous symmetry breaking at arbitrarily high temperatures, feature topological defects? Topological defects~\cite{Kibble:1976sj,Zeldovich:1974uw,Preskill:1979zi,Zurek:1985qw} are usually associated with a symmetry that is broken at low temperatures and restored upon heating, so that they disappear above the critical temperature. In a phase with infinite heat order there is no such temperature. Here we determine under which conditions monopoles, domain walls and strings occur in such a phase, and what determines the temperature dependence of their masses and tensions.

The expectation that internal symmetries are restored at sufficiently high temperatures~\cite{Kirzhnits:1972ut,Dolan:1973qd} can be evaded already in a theory of two interacting scalar multiplets, as shown long ago by Weinberg~\cite{Weinberg:1974hy}. A negative quartic cross-coupling, compatible with the boundedness of the scalar potential, can induce a negative thermal mass squared for one of the two multiplets. The phenomenological implications of symmetry non-restoration were first investigated by Mohapatra and Senjanovi\'c~\cite{Mohapatra:1979qt,Mohapatra:1979vr} and subsequently explored in a variety of particle physics settings~\cite{Dvali:1996zr,Bajc:1996kj,Riotto:1997tf,Bajc:1999cn,Meade:2018saz,Carena:2021onl}, including as a way to avoid monopoles and domain walls~\cite{Langacker:1980kd,Salomonson:1984rh,Dvali:1995cj,Dvali:1995cc,Bajc:1997ky,Okada:2026bvd}.

At first sight one might expect the ordered phase to be entropically disfavoured. However, the same negative cross-coupling responsible for symmetry breaking reduces the masses of the excitations of the second multiplet in the background of the first. For a sufficiently large number of degrees of freedom in the second sector, the ensuing gain in entropy can more than compensate for the loss in the first. This provides a simple realisation of \emph{entropic order}~\cite{Han:2025eiw,Huang:2025gvi,Andriolo:2026udg}. In the following we refer to the second sector as the \emph{heat sink}.

Symmetry non-restoration over an extended range of temperatures~\cite{Bimonte:1995sc,Roos:1995vm,Pietroni:1996zj,Gavela:1998ux,Jansen:1998rj,Bimonte:1999tw,Pinto:1999pg} does not imply that the symmetry remains broken in the limit $T\to\infty$. In fact, for an effective field theory the temperature will eventually exceed its ultraviolet (UV) cutoff~\cite{Orloff:1996yn}. Whether infinite heat order occurs is therefore a question that is well posed in UV-complete quantum field theories.

An interesting class of examples is provided by conformal field theories for which the temperature is the only scale. In this case spontaneous symmetry breaking at any given nonzero temperature implies symmetry breaking at all nonzero temperatures~\cite{Chai:2020zgq,Buchel:2020thm,Chaudhuri:2020xxb,Chaudhuri:2021dsq,Chai:2021djc,Chai:2021tpt,Liendo:2022bmv,Harder:2026jjr}. Related developments involving several interacting scalar sectors can be found in Refs.~\cite{Smolkin:2026wij,Chaudhuri:2026ges}. Persistent breaking of a discrete symmetry has also been investigated in $2+1$ dimensions~\cite{Hawashin:2024dpp,Komargodski:2024zmt,Hawashin:2025ikp,Smolkin:2026bxa,Smolkin:2026zur}, and anomalies can enforce order at all temperatures~\cite{Komargodski:2017dmc}. In the case of continuous internal symmetries, for which conventional spontaneous symmetry breaking is precluded at finite temperature in two spatial dimensions~\cite{Mermin:1966fe,Hohenberg:1967zz}, topological defects play a particularly interesting role. The unbinding of vortex--antivortex pairs determines whether the quasi-long-range order characteristic of the Berezinskii--Kosterlitz--Thouless phase~\cite{Berezinskii:1970pzv,Kosterlitz:1973xp} persists at arbitrarily high temperatures~\cite{Hawashin:2026smh,Chowdhury:2026wvs}.

In Ref.~\cite{Bajc:2020gpa} we initiated a systematic investigation of the high-temperature behaviour of four-dimensional gauge-Yukawa theories featuring either a Gaussian or an interacting UV fixed point. Of particular relevance here are completely asymptotically free theories for which all marginal couplings vanish in the UV. In four dimensions asymptotic freedom requires non-Abelian gauge interactions~\cite{Gross:1973id,Politzer:1973fx,Coleman:1973sx}. Requiring in addition that the scalar self-interactions be asymptotically free severely restricts the allowed matter content and couplings~\cite{Gross:1973ju,Cheng:1973nv,Callaway:1988ya,Giudice:2014tma,Holdom:2014hla,Pelaggi:2015kna,Pica:2016krb,Einhorn:2017jbs,Hansen:2017pwe,Cacciapaglia:2026pwh}. Along a fixed flow the scalar quartic couplings and the squared gauge couplings approach zero logarithmically with fixed ratios. Consequently, the very cross-coupling responsible for symmetry non-restoration can no longer be chosen independently of the remaining couplings.

Despite these constraints, we showed in the Veneziano limit~\cite{Bajc:2020gpa} that infinite heat order can be realised with two scalar multiplets transforming according to either the fundamental or the adjoint representation of their respective gauge groups. More recently, in Ref.~\cite{Bajc:2026ppk} we established that the phenomenon persists for a finite number of colours and flavours in the fundamental case. The latter theory, however, does not support topologically stable monopoles, domain walls or strings.

In this work we show that a simple change in the representation of the scalar field acquiring a thermal expectation value allows for a rich spectrum of topological defects. We consider a real scalar $\Sigma$ transforming according to the adjoint representation of $SU(N_1)$ and impose a $\mathbb Z_2$ symmetry under which $\Sigma\to-\Sigma$. We investigate two distinct realisations of the heat sink, namely $\NN$ complex scalars in the fundamental representation of $SU(N)$ (Model~A) and a real scalar in the adjoint representation of $SU(N_2)$ (Model~B). The latter extends the adjoint model of Ref.~\cite{Bajc:2020gpa} to finite numbers of colours and flavours. Solving the fixed-flow equations at finite $N_1$, we find examples of infinite heat order starting at $N_1=7$.

In both models the high-temperature symmetry-breaking pattern is $SU(N_1)\to S(U(k)\times U(N_1-k))$, with $k=\lceil N_1/2\rceil$, allowing for 't~Hooft--Polyakov monopoles~\cite{tHooft:1974kcl,Polyakov:1974ek}. Interestingly, the fate of the discrete symmetry depends on whether the number of colours is odd or even. For odd $N_1$ the two eigenvalues of $\langle\Sigma\rangle$ have different multiplicities and therefore $\langle\Sigma\rangle$ and $-\langle\Sigma\rangle$ are gauge inequivalent. The spontaneous breaking of the global $\mathbb Z_2$ gives rise to domain walls. For even $N_1$ the two eigenvalues have equal multiplicities and opposite signs. A gauge transformation interchanging the two blocks then maps $\langle\Sigma\rangle$ into $-\langle\Sigma\rangle$ and simultaneously reverses the sign of the unbroken $U(1)$ generator. Upon gauging the internal $\mathbb Z_2$ one obtains Alice strings~\cite{Schwarz:1982ec,Alford:1990mk,Bucher:1991qhl}, with the remarkable property that a particle charged under the unbroken $U(1)$, when transported around such a string, returns with the opposite charge.

An intriguing consequence of complete asymptotic freedom is that the monopole becomes increasingly massive even in units of the temperature. Setting $t=\ln(T/\Lambda)$, with $\Lambda$ the dynamical scale of the $SU(N_1)$ gauge theory, we find for the monopole mass, the Alice string tension and the domain-wall tension, respectively,
\[
 M_{\rm mon}\sim T\sqrt t,\qquad
 \mu_{\rm str}\sim T^2,\qquad
 \sigma_{\rm wall}\sim T^3/\sqrt t\,.
\]
The different powers of the logarithm have a simple geometrical origin. The characteristic energy density scales as $T^4/t$, while the monopole and string radii as well as the wall thickness scale as $\sqrt t/T$. Integrating the energy density over the directions transverse to each defect yields the above temperature dependence. The cosmological production and evolution of these defects will be addressed in a separate work~\cite{Muco:2026cosmo}.

The paper is organised as follows. In Sec.~\ref{sec:general} we establish the general properties of infinite heat order: we introduce the fixed flows and the thermal masses, show that a scalar multiplet cannot order through its own interactions, derive the minimal size of the heat sink and give the thermodynamic interpretation. In Sec.~\ref{sec:models} we introduce Models~A and~B, including the first finite-$N$ corrections of Model~B, determine when infinite heat order exists, derive the symmetry-breaking pattern and fix the benchmarks. Section~\ref{sec:defects} is devoted to the topological defects: after their classification and the universal scaling of their sizes and energies, we determine the profiles and energies of monopoles, domain walls and strings, and compare their temperature dependence. We present our conclusions in Sec.~\ref{sec:concl}. Appendix~\ref{sec:modelB-largeN} contains the next-to-leading-order analysis of Model~B in the large-$N$ expansion, and Appendix~\ref{app:ff} the fixed-flow analysis: the no-go results for small gauge groups, the bound on the heat sink, the linear stability of the fixed flows and the complete set of fixed flows of the $SU(9)$ benchmarks.

\section{General properties of infinite heat order}\label{sec:general}
At temperatures large compared with every mass scale of the theory, the phase is decided by the sign of the thermal mass of the order parameter. On a fixed flow, the quartic couplings and the squares of the gauge and Yukawa couplings fall as $1/t$, where $t=\ln(T/\Lambda)$. The sign of the leading thermal mass squared depends on the field content and the choice of fixed flow. Complete asymptotic freedom requires non-Abelian gauge interactions \cite{Coleman:1973sx,Gross:1973ju,Cheng:1973nv,Pica:2016krb}. A scalar that is a gauge singlet can be asymptotically free only through Yukawa couplings to charged fermions, because without them its quartic coupling grows in the ultraviolet. It was shown in Ref.~\cite{Bajc:2020gpa} that such a scalar, with an $O(d)$-symmetric potential, cannot order at high temperature even when it is coupled to other scalars through portals. The field that orders must therefore be charged under a non-Abelian gauge group. In this section we establish when its thermal mass can be negative. The gauge group, the representations of the scalars and of the fermions, the scalar potential and the Yukawa couplings are kept general. A scalar multiplet whose potential is bounded from below gives itself a positive thermal mass, and therefore cannot order by itself. A second multiplet coupled to it through a negative quartic portal, the heat sink, can make its thermal mass negative, but only if the heat sink has sufficiently many components. Only one of the two sectors can order, and the heat sink remains symmetric after the other has condensed. The ordered phase is the state of higher entropy.

\subsection{Fixed flows and thermal masses}\label{sec:ff}
Consider a gauge theory with gauge group $\prod_iG_i$, where the $G_i$ are simple factors with gauge couplings $g_i$, real scalar fields $\phi_a$, where $a$ runs over all real components, and Weyl fermions $\psi$. The scalar potential $V$ is purely quartic, and the Yukawa couplings are $\tfrac12\phi_a\,\psi\,Y^a\psi+{\rm h.c.}$, with $Y^a$ symmetric matrices in the space of the fermions. The representations are left arbitrary. The theory is completely asymptotically free (CAF) if every coupling runs to zero in the ultraviolet. Let $\lambda_k$ be the quartic couplings in $V$. We absorb a loop factor of $16\pi^2$ into the couplings and the potential, and define the normalised gauge couplings $\alpha_i$, the normalised quartic couplings $x_k$ and the normalised potential $\mathcal V$ by
\begin{equation}\label{eq:conv}
\alpha_i=\frac{g_i^2}{16\pi^2}\,,\qquad x_k=\frac{\lambda_k}{16\pi^2}\,,\qquad \mathcal V=\frac{V}{16\pi^2}\,,
\end{equation}
so that $\mathcal V$ is the potential $V$ with every $\lambda_k$ replaced by $x_k$.

With $t=\ln(\mu/\Lambda)$, where $\mu$ is the renormalisation scale, the gauge couplings run as
\begin{equation}\label{eq:gauge}
\frac{d\alpha_i}{dt}=-2\beta_{0,i}\alpha_i^2-2\beta_{1,i}\alpha_i^3\,,\qquad \alpha_i(t)\simeq\frac{\hat\alpha_i}{t}\,,\quad\hat\alpha_i=\frac1{2\beta_{0,i}}\,,
\end{equation}
with the one- and two-loop coefficients $\beta_{0,i},\beta_{1,i}$ determined by the matter content \cite{Gross:1973id,Politzer:1973fx,Caswell:1974gg,Jones:1974mm,Machacek:1983tz}. The scale $\Lambda$ is the integration constant in the running of the gauge coupling of the ordered sector. Only the one-loop term is needed in this section.

The one-loop $\beta$-functions of the quartic couplings, $\beta_{x_k}=dx_k/dt$, are quadratic in the quartic couplings, the gauge couplings and the squares of the Yukawa couplings \cite{Machacek:1984zw,Luo:2002ti}. Together with the $\beta$-functions of the Yukawa couplings they admit \emph{fixed flows} \cite{Cheng:1973nv,Giudice:2014tma,Pelaggi:2015kna}, solutions on which the gauge couplings, the quartic couplings and the squares of the Yukawa couplings all fall as $1/t$ with constant coefficients,
\begin{equation}\label{eq:hats}
\alpha_i=\frac{\hat\alpha_i}{t}\,,\qquad x_k=\frac{\hat x_k}{t}\,,\qquad Y^a=\frac{4\pi\,\hat Y^a}{\sqrt t}\,.
\end{equation}
On a fixed flow the ratios of the quartic couplings and the squared gauge and Yukawa couplings do not change with scale, and the analysis of complete asymptotic freedom is based on these solutions. Substituting Eq.~(\ref{eq:hats}) and multiplying by $t^2$ gives the \emph{fixed-flow equations}
\begin{equation}\label{eq:ff}
-\hat x_k=\beta_{x_k}(\hat x,\hat\alpha,\hat Y)\,,
\end{equation}
which together with the analogous equations for the Yukawa couplings are a set of algebraic equations that determine the constants $\hat x_k$ and $\hat Y^a$ for a given field content. They may have more than one solution, and we retain those for which the potential is bounded from below, which we call \emph{bounded fixed flows}. Throughout, a hat denotes the coefficient of $1/t$ of a gauge or quartic coupling, or of $1/\sqrt t$ of a Yukawa coupling, on a fixed flow. For the gauge couplings it is fixed by the one-loop running of Eq.~(\ref{eq:gauge}), $\hat\alpha_i=1/(2\beta_{0,i})$.

At finite temperature we set $\mu=T$, so that $t=\ln(T/\Lambda)$. A different choice, $\mu=cT$ with $c$ of order one, changes our results only at relative order $1/t$. At leading order in the high-temperature expansion \cite{Dolan:1973qd,Weinberg:1974hy} the thermal mass matrix of the scalars is
\begin{equation}\label{eq:Pi}
m^2_{ab}=\frac{T^2}{24}\,\partial_a\partial_b\nabla^2V\Big|_{\phi=0}+\frac{T^2}{4}\sum_ig_i^2\,C_2^{(i)}\delta_{ab}+\frac{T^2}{24}\,\Tr\big(Y^{a\dagger}Y^b+Y^{b\dagger}Y^a\big)\,,
\end{equation}
where $\partial_a=\partial/\partial\phi_a$, $\nabla^2=\partial_c\partial_c$ is the Laplacian in field space, and $C_2^{(i)}$ is the quadratic Casimir, under the $i$-th gauge factor, of the multiplet to which $\phi_a$ belongs. The first term is the scalar tadpole. The quartic vertex is $\partial_a\partial_b\partial_c\partial_dV$, and closing two of its legs into a thermal loop sums over the field that runs in the loop. This sum is the Laplacian. The second term is the gauge tadpole and the third is the fermion loop, with the trace taken over the fermions. The gauge and Yukawa terms are non-negative, and a scalar term has the sign of the quartic coupling that produces it. At this order the effective potential is, up to a term independent of the fields,
\begin{equation}\label{eq:Veff}
V_{\rm eff}(\phi,T)=V(\phi)+\tfrac12\,m^2_{ab}\,\phi_a\phi_b\,,
\end{equation}
where $V$ is the tree-level potential with all couplings evaluated at $\mu=T$. Equation~(\ref{eq:Veff}) arises as follows. In a constant background $\phi$ the scalars, the gauge bosons and the fermions of the bath acquire masses that depend on $\phi$, which we denote collectively by $M(\phi)$. The squared masses of the scalars are the eigenvalues of $\partial_a\partial_bV$, those of the gauge bosons are $g_i^2$ times a quadratic form in $\phi$, and the mass matrix of the fermions is $\phi_aY^a$. In all cases $M^2$ is a coupling times $\phi^2$. For $M\ll T$ each real scalar, each polarisation of a gauge boson and each Weyl fermion of mass $M$ adds $T^2M^2/24$ to the free energy \cite{Dolan:1973qd}, and the sum over the bath is the second term of Eq.~(\ref{eq:Veff}). The zero-temperature one-loop correction does not appear as a separate term. Its logarithms, $M^4\ln(M^2/\mu^2)$, cancel against those of the thermal loop. What remains is proportional to $M^4\ln(\mu/T)$, and with $\mu=T$ it reduces to a quartic term of relative order $1/t$.

For an irreducible multiplet $m^2_{ab}=m^2\delta_{ab}$. On a fixed flow each contribution to the thermal mass squared divided by $T^2$ scales as $1/t$. We therefore define the dimensionless thermal mass $\bar m^2$ by
\begin{equation}\label{eq:muhat}
\bar m^2\equiv\frac{24\,t\,m^2}{16\pi^2T^2}\,.
\end{equation}
The factor $16\pi^2$ matches the normalisation of Eq.~(\ref{eq:conv}), and the factor $24$ takes out the $T^2/24$ of the scalar tadpole, as in Ref.~\cite{Bajc:2026ppk}. On a fixed flow $\bar m^2$ is a constant determined by the fixed-flow couplings, and away from it we write $\bar m^2(t)$. If $\bar m^2$ is negative on the fixed flow, the thermal mass is negative at arbitrarily high temperature and the symmetry is broken there. This is infinite heat order.

The thermal mass of a scalar multiplet $\phi_i$ separates into the part generated by its own sector and the part generated by the other scalar multiplets,
\begin{equation}\label{eq:selfdef}
m_i^2=m^2_{i,\rm self}+m^2_{i,\rm portal}\,,
\end{equation}
with
\begin{equation}\label{eq:selfparts}
\begin{aligned}
\frac{m^2_{i,\rm self}}{16\pi^2T^2}\,\delta_{ab}&=\frac1{24}\,\partial_a\partial_b\nabla_i^2\,\mathcal V_i+\frac14\sum_kC_2^{(k)}\alpha_k\,\delta_{ab}+\frac{h_i}{12}\,\delta_{ab}\,,\\
\frac{m^2_{i,\rm portal}}{16\pi^2T^2}\,\delta_{ab}&=\frac1{24}\,\partial_a\partial_b\sum_{j\neq i}\nabla_j^2\,\mathcal V\,.
\end{aligned}
\end{equation}
Here $\mathcal V_i$ is the part of the potential that contains only $\phi_i$, $\nabla_j^2$ is the Laplacian over the components of the multiplet $\phi_j$, and $a,b$ label components of $\phi_i$. The last term of the self part is the fermion loop of Eq.~(\ref{eq:Pi}), written with the normalised Yukawa coupling of the multiplet, $h_i\equiv\tfrac{1}{16\pi^2n_i}\sum_{a}\Tr\,Y^{a\dagger}Y^a\ge0$, where the sum runs over the $n_i$ components of $\phi_i$. The self part comes from the quartic self-interactions of $\phi_i$, from the gauge bosons under which it is charged, and from the fermions to which it couples. The portal part comes from the quartic couplings that connect $\phi_i$ to the other multiplets, and is absent in a theory with a single scalar multiplet.

These are leading-order results. The next term in the expansion of the thermal loop in powers of $M/T$ is $-TM^3/(12\pi)$ for each bosonic degree of freedom \cite{Dolan:1973qd,Arnold:1992rz}. It is the contribution of the modes of zero Matsubara frequency, which are the long-wavelength modes of the bath, and it is not analytic in $M^2$. Its ratio to the leading term $T^2M^2/24$ is $2M/(\pi T)$. In the ordered phase the condensate is of order $T$ and the couplings are of order $1/t$, so that $M^2\sim T^2/t$ and the cubic term is suppressed by $t^{-1/2}$. This suppression is relative to each contribution to the thermal mass separately. When the thermal mass is a small difference of large contributions, as in Sec.~\ref{sec:bench}, the cubic term must be compared with the difference. Two-loop corrections are suppressed by $1/t$. All corrections vanish as $T\to\infty$, so the sign of $\bar m^2$ fixes the phase at asymptotically high temperature. They fall only as a power of $\ln T$, however, and at lower temperature they can change the sign of the thermal mass and end the order. Next-to-leading corrections of this kind reduce or remove the region of symmetry non-restoration in the models of Refs.~\cite{Bimonte:1995sc,Bimonte:1995xs}. Non-restoration beyond perturbation theory was studied with renormalisation-group, lattice and other non-perturbative methods in Refs.~\cite{Roos:1995vm,Pietroni:1996zj,Gavela:1998ux,Jansen:1998rj,Bimonte:1999tw,Pinto:1999pg}.

\subsection{A scalar cannot order by itself}\label{sec:alone}
Consider a scalar multiplet with $n$ real components, $\phi_a$, that transforms irreducibly under the gauge and global symmetries, so that its only quadratic invariant is $\phi\cdot\phi$. Its potential is purely quartic, and we write it as
\begin{equation}\label{eq:V1inv}
\mathcal V_1(\phi)=\sum_kx_k\,I_k(\phi)\,,
\end{equation}
where $I_k(\phi)$ are the independent quartic invariants of the multiplet and $x_k$ are the normalised quartic couplings of Eq.~(\ref{eq:conv}). The thermal mass matrix of the multiplet is proportional to the identity, and we write its self part as $m^2_{\rm self}$. For a single multiplet we suppress the sector index and write $h$ for its Yukawa contribution, defined below Eq.~(\ref{eq:selfparts}). The thermal fluctuations of $\phi$ are isotropic in field space, so the scalar tadpole samples the potential equally in every direction and only its average over the unit sphere $\phi\cdot\phi=1$ survives. This average is
\begin{equation}\label{eq:avgdef}
\big\langle\mathcal V_1\big\rangle_{S^{n-1}}\equiv\frac{\displaystyle\int_{\phi\cdot\phi=1}d\Omega\;\mathcal V_1(\phi)}{\displaystyle\int_{\phi\cdot\phi=1}d\Omega}=\sum_kx_k\,\big\langle I_k\big\rangle_{S^{n-1}}\,,
\end{equation}
where $d\Omega$ is the area element of the sphere. It is linear in the couplings, and the coefficients $\langle I_k\rangle_{S^{n-1}}$ are numbers fixed by the representation. For a homogeneous quartic polynomial,
\begin{equation}\label{eq:pizzetti}
\nabla^2\nabla^2\,\mathcal V_1=8n(n+2)\,\langle\mathcal V_1\rangle_{S^{n-1}} \,,
\end{equation}
and the trace of the first of Eqs.~(\ref{eq:selfparts}) gives
\begin{equation}\label{eq:avg}
\frac{m^2_{\rm self}}{16\pi^2T^2}=\frac{n+2}{3}\,\sum_kx_k\,\big\langle I_k\big\rangle_{S^{n-1}}+\frac14\sum_iC_2^{(i)}\alpha_i+\frac h{12} \,.
\end{equation}
The self part of the thermal mass is the average of the multiplet's own quartic potential over the directions in field space, plus the gauge tadpole and the fermion loop. If the potential is bounded from below all three terms are non-negative, so the multiplet cannot generate a negative leading thermal mass through its own scalar, gauge and Yukawa interactions. This is the classic result of Ref.~\cite{Weinberg:1974hy}: a single scalar multiplet always has its symmetry restored at high temperature.

For use in Sec.~\ref{sec:sink} we also bound the self part from below. We define
\begin{equation}\label{eq:q1}
q_1\equiv4\min_{\phi\cdot\phi=1}\mathcal V_1(\phi)=4\min_{\phi\cdot\phi=1}\,\sum_kx_k\,I_k(\phi)\,,
\end{equation}
which is the quartic coefficient along the direction in field space in which the potential is smallest, normalised as the coefficient of $(\tfrac12\phi\cdot\phi)^2$. This is a definition and involves no assumption: $q_1$ is a function of the couplings $x_k$ alone. The potential is bounded from below if and only if $q_1\ge0$, and we require $q_1>0$. Since $\mathcal V_1(\phi)\ge\tfrac{q_1}{4}(\phi\cdot\phi)^2$ for every $\phi$, the average satisfies $\langle\mathcal V_1\rangle_{S^{n-1}}\ge q_1/4$, and Eq.~(\ref{eq:avg}) gives
\begin{equation}\label{eq:avgbound}
\frac{m^2_{\rm self}}{16\pi^2T^2}\ \ge\ \frac{n+2}{12}\,q_1+\frac14\sum_iC_2^{(i)}\alpha_i+\frac h{12} \,.
\end{equation}
The simplest case is the $O(n)$ model. It has the single invariant $I=\tfrac14(\phi\cdot\phi)^2$, so that $\mathcal V_1=\tfrac x4(\phi\cdot\phi)^2$, $\langle I\rangle_{S^{n-1}}=\tfrac14$ and $q_1=x$. The inequality is then saturated, and without gauge and Yukawa couplings $m^2_{\rm self}/(16\pi^2T^2)=(n+2)x/12$. With several invariants the potential depends on the direction in field space, and $q_1$ is the combination of the $x_k$ obtained along the direction that minimises it. For the adjoint of $SU(N_1)$ it is given in Sec.~\ref{sec:breaking}. In all cases the self part is positive, and a negative thermal mass can only come from the portal part.

\subsection{The heat sink}\label{sec:sink}
Consider now two real scalar multiplets $\phi_1$ and $\phi_2$ with $n_1$ and $n_2$ components, each satisfying the assumptions of Sec.~\ref{sec:alone}. We denote the gauge groups of sectors 1 and 2 by $G_1$ and $G_2$, respectively. We assume that the only quartic invariant that contains both is the product of their quadratic invariants. This is automatic when the two multiplets are charged under different gauge groups. Two multiplets charged under the same group can have further mixed invariants, and we do not consider this case. The potential is then
\begin{equation}\label{eq:portal}
\mathcal V(\phi_1,\phi_2)=\mathcal V_1(\phi_1)+\mathcal V_2(\phi_2)+\frac p4(\phi_1\cdot\phi_1)(\phi_2\cdot\phi_2)\,,
\end{equation}
where $\mathcal V_i$ contains the quartic self-interactions of sector $i$ and $p$ is the portal coupling. The gauge and Yukawa interactions of the two sectors do not appear in the potential. They enter the thermal masses through the self parts, Eq.~(\ref{eq:avg}). We take the two sectors to be in thermal equilibrium at a common temperature $T$.

The portal is the only term of the potential that contains both fields, and it gives the portal part of each thermal mass, the second of Eqs.~(\ref{eq:selfparts}). For $\phi_1$ the field in the loop is $\phi_2$. Since $\nabla_2^2(\phi_2\cdot\phi_2)=2n_2$, each of the $n_2$ components of $\phi_2$ contributes $p/24$, and the portal part of $m_1^2/(16\pi^2T^2)$ is $n_2p/24$. In the same way the portal part of $m_2^2/(16\pi^2T^2)$ is $n_1p/24$. The thermal masses at $\phi_1=\phi_2=0$ are therefore
\begin{equation}\label{eq:sinkmasses}
\frac{m_1^2}{16\pi^2T^2}=\frac{m_{1,\mathrm{self}}^2}{16\pi^2T^2}+\frac{n_2p}{24}\,,\qquad
\frac{m_2^2}{16\pi^2T^2}=\frac{m_{2,\mathrm{self}}^2}{16\pi^2T^2}+\frac{n_1p}{24}\,.
\end{equation}
The portal part of each mass has the sign of $p$ and is proportional to the number of components of the other multiplet. For $p<0$ it lowers both masses. The self parts contain the gauge and Yukawa contributions and are positive. For each sector we define, as in Eq.~(\ref{eq:q1}),
\begin{equation}\label{eq:sinkdefinitions}
\rho_i\equiv\frac12\phi_i\cdot\phi_i\,,\qquad q_i\equiv4\min_{\phi_i\cdot\phi_i=1}\mathcal V_i(\phi_i)\,,\qquad i=1,2\,.
\end{equation}
By Eq.~(\ref{eq:avgbound}) the self parts satisfy
\begin{equation}\label{eq:sinkselfbound}
\frac{m_{i,\mathrm{self}}^2}{16\pi^2T^2}\ \geq\ \frac{n_i+2}{12}\,q_i+\frac14\,C_2^{(i)}\alpha_i+\frac{h_i}{12}\ \geq\ \frac{n_i+2}{12}\,q_i\,,
\end{equation}
where $C_2^{(i)}$ is the quadratic Casimir of $\phi_i$ under its own gauge group and $\alpha_i$ is the corresponding gauge coupling. In the last step we have dropped the gauge and Yukawa contributions, which are non-negative, so the conditions derived below are necessary and not sufficient.
At fixed couplings, the self contribution to $m_1^2$ is independent of $n_2$, while the magnitude of the portal contribution grows linearly with $n_2$. A sufficiently large second sector can therefore make $m_1^2$ negative, provided that $p$ can be negative enough. We call this second sector the \emph{heat sink}.

How negative $p$ can be is limited by the requirement that the potential remain bounded from below. The portal depends only on the magnitudes $\rho_i$, so the directions of the two fields can be chosen independently. Along the directions of smallest quartic coefficient the potential is
\begin{equation}\label{eq:softest}
\mathcal V=q_1\rho_1^2+q_2\rho_2^2+p\rho_1\rho_2\,,
\end{equation}
which is strictly positive away from the origin for
\begin{equation}\label{eq:bounded}
q_1>0\,,\qquad q_2>0\,,\qquad -2\sqrt{q_1q_2}<p<0\,.
\end{equation}

For sector 1 to order, the portal part must exceed the self part, $n_2|p|/24>m_{1,\mathrm{self}}^2/(16\pi^2T^2)\ge(n_1+2)q_1/12$, so $|p|>2(n_1+2)q_1/n_2$. Combined with the stability condition $|p|<2\sqrt{q_1q_2}$ this gives
\begin{equation}\label{eq:sinkbound}
n_2>(n_1+2)\sqrt{\frac{q_1}{q_2}}\,.
\end{equation}
The condition is necessary but not sufficient, and it extends to any number of sectors. Let $\phi_1$ be coupled to several multiplets $\phi_j$ through portals $\tfrac{p_{1j}}4(\phi_1\cdot\phi_1)(\phi_j\cdot\phi_j)$. Boundedness of the potential in each pair requires $|p_{1j}|<2\sqrt{q_1q_j}$ for the negative portals, and $m_1^2<0$ requires $\sum_jn_j|p_{1j}|>2(n_1+2)q_1$. Therefore
\begin{equation}\label{eq:sinkboundmany}
\sum_{j\neq1}n_j\sqrt{\frac{q_j}{q_1}}>n_1+2\,,
\end{equation}
where the sum runs over the sectors with a negative portal to $\phi_1$. In the rest of this section we return to two sectors.

Although the negative portal lowers both thermal masses, the two cannot be negative at the same time. Applying the same argument to sector 2 would also require $|p|>2(n_2+2)q_2/n_1$. Multiplying the two requirements gives
\begin{equation}\label{eq:sinkexclusion}
p^2>4q_1q_2\frac{(n_1+2)(n_2+2)}{n_1n_2}>4q_1q_2\,,
\end{equation}
in contradiction with stability. We also need to check whether the heat sink remains symmetric after sector 1 condenses. Its positive thermal mass at the origin is not sufficient to establish this, because the negative portal lowers its mass in the background of the first field.

Suppose that $m_1^2<0$. We first find the minimum with $\phi_2=0$, then check its stability against a condensate in sector 2. Since the thermal mass is independent of the direction of $\phi_1$, the condensate lies along the direction that minimises its quartic potential. Along this direction, the field-dependent part of the leading thermal potential is
\begin{equation}\label{eq:sinkthermalpotential}
V_{\mathrm{eff}}(\rho_1,T)=m_1^2(T)\rho_1+16\pi^2q_1\rho_1^2\,.
\end{equation}
Minimising over $\rho_1$ gives
\begin{equation}\label{eq:sinkcondensate}
\rho_{1,\min}=-\frac{m_1^2}{32\pi^2q_1}\,,
\end{equation}
which is positive since $m_1^2<0$ and $q_1>0$. In this background the portal term $16\pi^2p\,\rho_{1,\min}\rho_2=\tfrac12\big(16\pi^2p\,\rho_{1,\min}\big)\phi_2\cdot\phi_2$ shifts the heat-sink mass by $\Delta m_2^2=16\pi^2p\,\rho_{1,\min}$. The effective thermal mass becomes
\begin{equation}\label{eq:sinkeffectivemass}
m_{2,\mathrm{eff}}^2=m_2^2+16\pi^2p\,\rho_{1,\min}
=m_2^2-\frac{p\,m_1^2}{2q_1}\,.
\end{equation}
The shift is negative for $p<0$, so we must check that it does not make the heat-sink mass negative. Substituting Eq.~(\ref{eq:sinkmasses}) and using the lower bounds in Eq.~(\ref{eq:sinkselfbound}) gives
\begin{equation}\label{eq:m2eff}
\frac{m_{2,\mathrm{eff}}^2}{16\pi^2T^2}\geq\frac{n_2+2}{12}q_2+\frac{|p|}{12}-\frac{n_2p^2}{48q_1}\,.
\end{equation}
Stability requires $p^2<4q_1q_2$, so
\begin{equation}\label{eq:sinkpositive}
\frac{m_{2,\mathrm{eff}}^2}{16\pi^2T^2}>\frac{q_2}{6}+\frac{|p|}{12}>0\,.
\end{equation}
This minimum is also the global one. The thermal potential is bounded from below by $m_1^2\rho_1+m_2^2\rho_2+16\pi^2\big[q_1\rho_1^2+q_2\rho_2^2+p\rho_1\rho_2\big]$, with equality along the directions of smallest quartic coefficient. This function is convex in $(\rho_1,\rho_2)$ when $p^2<4q_1q_2$, so its local minimum on $\rho_{1,2}\ge0$ is unique. The heat sink therefore remains symmetric in the ordered background at this order, and the defect classification of Sec.~\ref{sec:defects} is determined by the ordered sector alone.

\subsection{Thermodynamic interpretation}\label{sec:thermo}
At high temperature one expects entropy to dominate the free energy and to favour the symmetric state. Infinite heat order appears to contradict this expectation. We show here that it does not. At leading order the ordered phase is the state of higher entropy, and the heat-sink mechanism of Sec.~\ref{sec:sink} is an entropy balance between the two sectors. This is entropic order in the sense of Ref.~\cite{Han:2025eiw}.

Two kinds of mass appear below, and we keep them apart by symbol. In a constant scalar background $\phi$ the particles of the bath acquire masses $M(\phi)$, which we call background masses. They follow from the Lagrangian and vanish at $\phi=0$, and $M^2$ is a coupling times $\phi^2$. The thermal masses $m$ of Sec.~\ref{sec:ff} are generated by the bath and act on the scalar. The free energy density relates the two. It is the effective potential of Eq.~(\ref{eq:Veff}), and in terms of the background masses, up to the field-independent free energy of the massless bath, it reads
\begin{equation}\label{eq:F}
F(\phi,T)=V(\phi)+\frac{T^2}{24}\Big[\sum_{\rm scalars}M_a^2(\phi)+3\sum_{\rm gauge}M_A^2(\phi)+\sum_{\rm Weyl}M_F^2(\phi)\Big]+O(T\,M^3)\,.
\end{equation}
The sums run over the real scalars, the gauge bosons, which have three polarisations each, and the Weyl fermions of the bath. Comparing with Eq.~(\ref{eq:Veff}) gives
\begin{equation}\label{eq:link}
\frac12\,m^2_{ab}\,\phi_a\phi_b=\frac{T^2}{24}\Big[\sum_{\rm scalars}M_a^2(\phi)+3\sum_{\rm gauge}M_A^2(\phi)+\sum_{\rm Weyl}M_F^2(\phi)\Big]\,.
\end{equation}
The thermal contribution to the free energy at quadratic order in the background fields is $T^2/24$ times the weighted sum of the background masses squared.

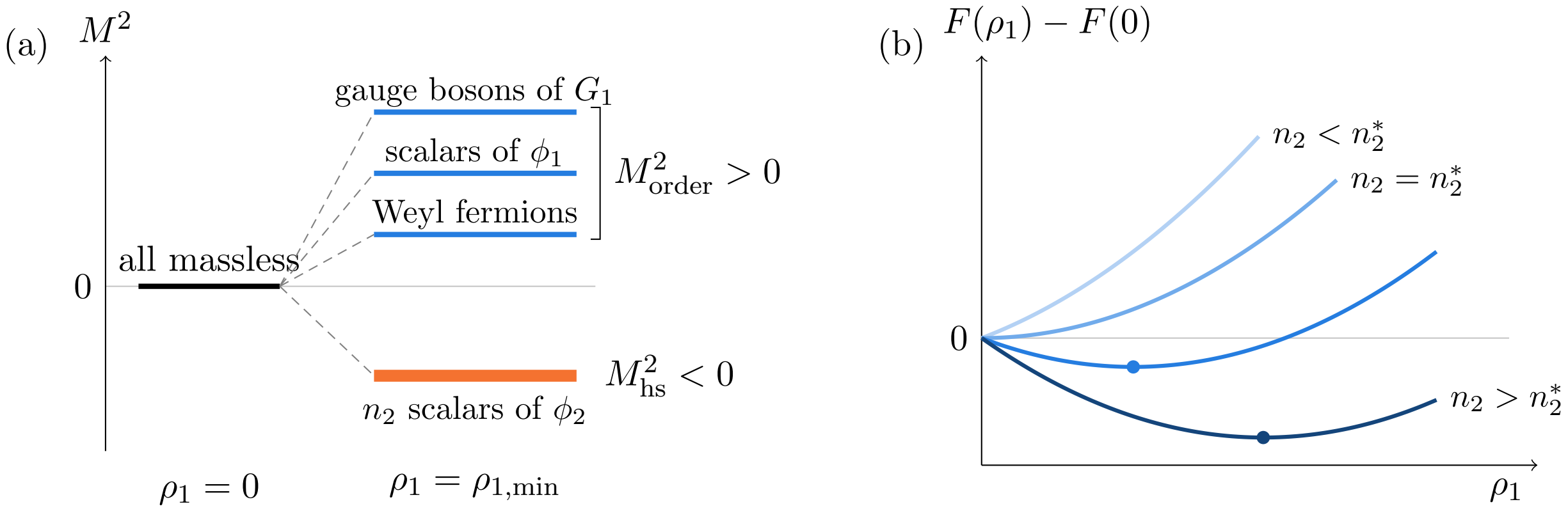
\begin{figure}[t]
\centering
\definecolor{ihoblue}{HTML}{257DE0}\definecolor{ihoorange}{HTML}{F47230}
\resizebox{\textwidth}{!}{%
\begin{tikzpicture}[x=1cm,y=1cm,font=\small]
\node[anchor=east] at (-0.45,2.55) {(a)};
\draw[gray!45] (0,0)--(5.2,0);
\draw[->] (0,-1.75)--(0,2.45) node[above] {$M^2$};
\node[left] at (0,0) {$0$};
\draw[line width=1.6pt] (0.35,0)--(1.85,0);
\node[above] at (1.1,0.02) {all massless};
\foreach \y/\lab in {1.85/{gauge bosons of $G_1$},1.2/{scalars of $\phi_1$},0.55/{Weyl fermions}}{
  \draw[gray,densely dashed] (1.85,0)--(2.85,\y);
  \draw[ihoblue,line width=1.6pt] (2.85,\y)--(5.0,\y);
  \node[above,font=\footnotesize,inner sep=1.5pt] at (3.92,\y) {\lab};
}
\draw[gray,densely dashed] (1.85,0)--(2.85,-0.95);
\draw[ihoorange,line width=3.6pt] (2.85,-0.95)--(5.0,-0.95);
\node[below,font=\footnotesize] at (3.92,-1.02) {$n_2$ scalars of $\phi_2$};
\draw (5.15,0.5)--(5.25,0.5)--(5.25,1.9)--(5.15,1.9);
\node[right] at (5.25,1.2) {$M^2_{\rm order}>0$};
\node[right] at (5.15,-0.95) {$M^2_{\rm hs}<0$};
\node[below] at (1.1,-1.85) {$\rho_1=0$};
\node[below] at (3.92,-1.85) {$\rho_1=\rho_{1,\min}$};
\begin{scope}[shift={(9.3,-0.55)}]
\node[anchor=east] at (-0.45,3.1) {(b)};
\draw[gray!45] (0,0)--(5.6,0);
\draw[->] (0,-1.35)--(0,3.0) node[above,xshift=20pt] {$F(\rho_1)-F(0)$};
\draw[->] (0,-1.35)--(5.9,-1.35) node[below left] {$\rho_1$};
\node[left] at (0,0) {$0$};
\draw[ihoblue!35,line width=1.2pt,domain=0:0.64,samples=40,smooth] plot ({4.6*\x},{2.5*(0.7*\x+\x*\x)});
\draw[ihoblue!65,line width=1.2pt,domain=0:0.82,samples=40,smooth] plot ({4.6*\x},{2.5*(\x*\x)});
\draw[ihoblue,line width=1.2pt,domain=0:1.05,samples=40,smooth] plot ({4.6*\x},{2.5*(-0.7*\x+\x*\x)});
\draw[ihoblue!55!black,line width=1.2pt,domain=0:1.05,samples=40,smooth] plot ({4.6*\x},{2.5*(-1.3*\x+\x*\x)});
\fill[ihoblue] ({4.6*0.35},{2.5*(-0.1225)}) circle (2pt);
\fill[ihoblue!55!black] ({4.6*0.65},{2.5*(-0.4225)}) circle (2pt);
\node[right,font=\footnotesize] at ({4.6*0.64},{2.5*0.86}) {$n_2<n_2^*$};
\node[right,font=\footnotesize] at ({4.6*0.82},{2.5*0.67}) {$n_2=n_2^*$};
\node[right,font=\footnotesize] at ({4.6*1.05},{2.5*(-0.26)}) {$n_2>n_2^*$};
\end{scope}
\end{tikzpicture}}
\caption{(a) Background masses of the particles of the bath. They vanish at $\rho_1=0$. At the condensate $\rho_{1,\min}$ the masses of the scalars of $\phi_1$, of the massive gauge bosons of $G_1$ and of the Weyl fermions coupled to $\phi_1$ add up to $M^2_{\rm order}>0$, while each of the $n_2$ scalars of the heat sink has $M^2_{\rm hs}<0$. (b) Free energy of Eq.~(\ref{eq:F2}) as a function of $\rho_1$, for increasing size $n_2$ of the heat sink at fixed couplings. The minimum moves away from the origin when $n_2$ exceeds $n_2^*$ of Eq.~(\ref{eq:nstar}). Both panels are schematic.}
\label{fig:thermo}
\end{figure}

We now specialise to the two sectors of Sec.~\ref{sec:sink}, with a constant background $\phi_1$ of size $\rho_1=\tfrac12\phi_1\cdot\phi_1$ in sector~1 and $\phi_2=0$. The particles that acquire a background mass fall into two groups. The first is the ordered sector: the scalars of $\phi_1$, the gauge bosons of $G_1$ that correspond to the generators broken by this background and acquire a mass through the Higgs mechanism, and the fermions that have Yukawa couplings to $\phi_1$. Fermions without Yukawa couplings remain massless, whatever their gauge charges. Their background masses are the $M_a$, $M_A$ and $M_F$ of Eq.~(\ref{eq:F}) that belong to sector~1. We denote their weighted sum by
\begin{equation}\label{eq:Morder}
M^2_{\rm order}\equiv\sum_{\phi_1}M_a^2+3\sum_{G_1}M_A^2+\sum_{\rm Weyl}M_F^2\,,
\end{equation}
where the three sums run over the scalars of $\phi_1$, the massive gauge bosons of $G_1$ and the Weyl fermions coupled to $\phi_1$. It is positive and proportional to $\rho_1$. The second group is the heat sink. Its $n_2$ scalars all acquire the same background mass through the portal,
\begin{equation}\label{eq:Mhs}
M^2_{\rm hs}=16\pi^2p\,\rho_1<0\,.
\end{equation}
Since $M^2_{\rm hs}<0$, the cubic term of Eq.~(\ref{eq:F}) is evaluated for the heat sink with its thermal mass included, $M^2_{\rm hs}\to m_2^2+M^2_{\rm hs}$~\cite{Arnold:1992rz,Bahl:2024ykv}. At the minimum this is $m^2_{2,\rm eff}$ of Eq.~(\ref{eq:sinkeffectivemass}), which is positive. The gauge bosons of $G_2$ and the fermions coupled to $\phi_2$ remain massless, because $\phi_1$ is neutral under $G_2$ and $\phi_2$ vanishes. Along the direction of smallest quartic coefficient the potential is $V=16\pi^2q_1\rho_1^2$, and Eq.~(\ref{eq:F}) becomes
\begin{equation}\label{eq:F2}
F(\rho_1)-F(0)=16\pi^2q_1\,\rho_1^2+\frac{T^2}{24}\Big[M^2_{\rm order}+n_2\,M^2_{\rm hs}\Big]\,,
\end{equation}
and by Eq.~(\ref{eq:link}) the two terms in the bracket are the self part and the portal part of the thermal mass of Eq.~(\ref{eq:selfdef}),
\begin{equation}\label{eq:parts}
\frac{T^2}{24}\,M^2_{\rm order}=m^2_{1,\rm self}\,\rho_1\,,\qquad
\frac{T^2}{24}\,n_2\,M^2_{\rm hs}=m^2_{1,\rm portal}\,\rho_1\,.
\end{equation}
The potential is positive, so a condensate forms only if the bracket of Eq.~(\ref{eq:F2}) is negative. The heat sink must outweigh the ordered sector, $n_2\,|M^2_{\rm hs}|>M^2_{\rm order}$. Both sides are proportional to $\rho_1$, so this is a condition on the size of the heat sink alone,
\begin{equation}\label{eq:nstar}
n_2>n_2^*\equiv\frac{M^2_{\rm order}}{|M^2_{\rm hs}|}=\frac{24}{|p|}\,\frac{m^2_{1,\rm self}}{16\pi^2T^2}\,.
\end{equation}
The self part grows as $T^2$, and $m^2_{1,\rm self}/(16\pi^2T^2)$ is the combination of couplings of Eq.~(\ref{eq:avg}). The temperature therefore drops out of $n_2^*$, which depends only on the couplings and is a constant on a fixed flow. At $n_2=n_2^*$ the self part and the portal part of the thermal mass cancel, $m^2_{1,\rm self}=|m^2_{1,\rm portal}|$, and $m_1^2=0$. For $n_2>n_2^*$ the portal part is the larger and $m_1^2<0$. The stability of the potential bounds $n_2^*$ from below by the right-hand side of Eq.~(\ref{eq:sinkbound}). For $n_2>n_2^*$ the free energy has its minimum at the condensate $\rho_{1,\min}$ of Eq.~(\ref{eq:sinkcondensate}) (Fig.~\ref{fig:thermo}).

The free energy shows which phase is realised, but not why. At fixed temperature the equilibrium state minimises the Helmholtz free energy density $F=E-TS$, where $E$ is the energy density and $S$ the entropy density. A phase can therefore be favoured because it has less energy or because it has more entropy. Both follow from $F$ through the thermodynamic relations
\begin{equation}\label{eq:thermorel}
S=-\frac{\partial F}{\partial T}\,,\qquad E=F+TS\,,
\end{equation}
the first of which is the statement $dF=-S\,dT$ at fixed volume. We use them to separate the two effects. A background mass $M$ entering Eq.~(\ref{eq:F}) with unit weight contributes
\begin{equation}\label{eq:ES}
\delta F=+\frac{T^2M^2}{24}\,,\qquad T\,\delta S=-\frac{T^2M^2}{12}\,,\qquad \delta E=-\frac{T^2M^2}{24}
\end{equation}
to the free energy, the entropy and the energy. The last two follow from the first, because $\delta F$ is proportional to $T^2$. A positive $M^2$ lowers the entropy and a negative one raises it. With Eq.~(\ref{eq:parts}) the entropy changes of the two groups are
\begin{equation}\label{eq:entropysplit}
T\,\Delta S_{\rm order}=-2\,m^2_{1,\rm self}\,\rho_1<0\,,\qquad
T\,\Delta S_{\rm hs}=-2\,m^2_{1,\rm portal}\,\rho_1=\frac{4\pi^2}{3}\,n_2\,|p|\,T^2\rho_1>0\,.
\end{equation}
The ordered sector loses entropy and the heat sink gains it. Without the heat sink only the loss is present, and no condensate forms.

At the minimum of Eq.~(\ref{eq:F2}), $\rho_1=\rho_{1,\min}$, the potential equals minus one half of the thermal term. The differences between the ordered and the symmetric phase are then
\begin{equation}\label{eq:balance}
\Delta F=\tfrac12\,m_1^2\,\rho_{1,\min}<0\,,\qquad \Delta E=3\,|\Delta F|\,,\qquad T\,\Delta S=T\,\Delta S_{\rm order}+T\,\Delta S_{\rm hs}=4\,|\Delta F|\,.
\end{equation}
The ordered phase has more energy than the symmetric one and more entropy, and the entropy term is the larger of the two. These relations hold at leading order. The running of the couplings corrects them at relative order $1/t$.

The results of Secs.~\ref{sec:alone} and \ref{sec:sink} can be read in these terms. A multiplet without a heat sink has only $M^2_{\rm order}$. A background $\phi_1$ then lowers the entropy of the bath, which is the entropic content of symmetry restoration \cite{Weinberg:1974hy,Dolan:1973qd}. A heat sink adds $n_2$ negative terms, and its gain exceeds the loss of the ordered sector only if $n_2$ is large enough, which is the bound of Eq.~(\ref{eq:sinkbound}). The portal cannot be strong enough to do this for both sectors without violating the stability bound of Eq.~(\ref{eq:bounded}), so only one sector orders.

\section{Two models with an adjoint order parameter}\label{sec:models}
We now introduce two models with infinite heat order and topological defects, which go beyond the model of Ref.~\cite{Bajc:2026ppk}. Both have a finite number of degrees of freedom, and the second extends to finite $N$ the theory studied in the Veneziano limit in Ref.~\cite{Bajc:2020gpa}.

The ordered sector is a gauge group $SU(N_1)$ with a real scalar $\Sigma$ in the adjoint representation. Its symmetries are the local $SU(N_1)$ and the global $\mathbb Z_2$ symmetry $\Sigma\to-\Sigma$, and its quartic potential is of the kind $a(\Tr\Sigma^2)^2+b\Tr\Sigma^4$. Its condensate breaks $SU(N_1)$ to a subgroup that contains an unbroken $U(1)$, and the global $\mathbb Z_2$ is broken or unbroken depending on $N_1$ (see the discussion in Sec.~\ref{sec:breaking}). The ordered phase therefore supports monopoles, domain walls when the $\mathbb Z_2$ is broken, and Alice strings when it is unbroken and gauged. The adjoint scalar thus gives the full set of defects, and it is the order parameter in both models.

The heat sink is a second gauge group with its own scalar multiplet. As discussed in Sec.~\ref{sec:sink}, only one of the two sectors can order. Hence, the heat sink stays symmetric, its gauge and global symmetries remain unbroken and it produces no defects. Its representation is therefore unconstrained by the defects and we consider the two simplest choices: $\NN$ fundamentals of $SU(N)$ (Model~A, Sec. \ref{sec:modelA}), and a second real adjoint of $SU(N_2)$ (Model~B, Sec. \ref{sec:modelB}). The two models share the ordered sector and differ only in the heat sink. They share the same necessary lower bound on the size of the heat sink (Sec.~\ref{sec:existence}) and support the same types of defects. Whether an ordered fixed flow exists, and the masses and tensions of the defects, depend on the heat sink.

In Sections \ref{sec:modelA} and \ref{sec:modelB} we introduce the two models and their main results. In Sec.~\ref{sec:existence} we determine when the ordered sector admits a bounded fixed flow and derive a lower bound on the size of the heat sink required for infinite heat order. Section~\ref{sec:breaking} is dedicated to the derivation of the symmetry breaking pattern of the ordered phase. Finally, Sec.~\ref{sec:bench} introduces the benchmark theories used in Sec.~\ref{sec:defects} and explains their choice.

\subsection{Model A: adjoint with a fundamental heat sink}\label{sec:modelA}
Let us first consider a theory with gauge group $SU(N_1)\times SU(N)$, with a real adjoint $\Sigma=\Sigma^AT^A$ of $SU(N_1)$ (i.e. $N_1^2-1$ real components), $\NN$ complex fundamentals of $SU(N)$ arranged as an $N\times\NN$ matrix $P$ ($2N\NN$ real components) with a global $U(\NN)$ symmetry, and $N_{f1}$, $N_{f2}$ Dirac fundamentals of the two factors of the gauge group. The matter content is summarised in Table~\ref{tab:fieldsA}.

\begin{table}[h]
\centering\small
\begin{tabular}{lcccc}
\toprule
field & $SU(N_1)$ & $SU(N)$ & global & degrees of freedom\\
\midrule
$\Sigma=\Sigma^AT^A$ & adjoint & 1 & $\mathbb Z_2:\ \Sigma\to-\Sigma$ & $N_1^2-1$ real scalars\\
$P$ ($N\times\NN$ matrix) & 1 & $\square$ & $U(\NN)$ & $2N\NN$ real scalars\\
$\psi_1$ ($N_{f1}$ Dirac) & $\square$ & 1 & $U(N_{f1})$ & $2N_1N_{f1}$ Weyl fermions\\
$\psi_2$ ($N_{f2}$ Dirac) & 1 & $\square$ & $U(N_{f2})$ & $2NN_{f2}$ Weyl fermions\\
\bottomrule
\end{tabular}
\caption{Field content of Model~A. By $T^A$ we denote the $SU(N_1)$ generators in the fundamental representation, normalised such that $\Tr T^AT^B=\tfrac12\delta^{AB}$; $\Sigma$ is a Hermitian traceless matrix with real components $\Sigma^A$.}
\label{tab:fieldsA}
\end{table}

The potential is
\begin{equation}\label{eq:VA}
\mathcal V_A=a\,(\Tr\Sigma^2)^2+b\,\Tr\Sigma^4+u\,(\Tr P^\dagger P)^2+v\,\Tr(P^\dagger PP^\dagger P)+p\,\Tr\Sigma^2\,\Tr P^\dagger P \,,
\end{equation}
which is the most general renormalisable potential once the $\mathbb Z_2$ global symmetry $\Sigma\to-\Sigma$ forbids $\Tr\Sigma^3$ and the Yukawa coupling $\bar\psi_1\Sigma\psi_1$. Charge conjugation, under which $\Sigma\to-\Sigma^T$, forbids the same two terms. We call $\Sigma\to-\Sigma$ the internal $\mathbb Z_2$: it acts on $\Sigma$ alone and leaves the gauge and fermion fields unchanged, whereas charge conjugation also acts on them, $A_\mu\to-A_\mu^T$ and $\psi_i\to\psi_i^c$. The two symmetries forbid the same terms, but they are different once gauged. For even $N_1$, gauging the internal $\mathbb Z_2$ gives Alice strings, around which the unbroken $U(1)$ charge changes sign, while gauging charge conjugation gives a line around which the charge is unchanged and which carries no energy (Sec.~\ref{sec:strings}). At one loop the gauge couplings run as in Eq.~(\ref{eq:gauge}), with
\begin{equation}\label{eq:b0A}
\beta_{0,1}=\tfrac72N_1-\tfrac23N_{f1}\,,\qquad\beta_{0,2}=\tfrac{11}{3}N-\tfrac16\NN-\tfrac23N_{f2}\,,
\end{equation}
and the $\beta$-functions of the quartic couplings, $\beta_a=da/dt$ with $t=\ln(\mu/\Lambda)$ (and likewise for $b$, $u$, $v$ and $p$), are
\begin{equation}\label{eq:beta1}
\begin{aligned}
\beta_a&=2(N_1^2+7)a^2+\tfrac{4(2N_1^2-3)}{N_1}ab+\tfrac{6(N_1^2+3)}{N_1^2}b^2-12N_1\alpha_1a+9\alpha_1^2+N\NN p^2\,,\\
\beta_b&=24ab+\tfrac{4(N_1^2-9)}{N_1}b^2-12N_1\alpha_1b+3N_1\alpha_1^2\,,\\
\beta_u&=4(N\NN+4)u^2+8(N+\NN)uv+12v^2-\tfrac{6(N^2-1)}{N}\alpha_2u+\tfrac{3(N^2+2)}{4N^2}\alpha_2^2+\tfrac{N_1^2-1}{2}p^2\,,\\
\beta_v&=24uv+4(N+\NN)v^2-\tfrac{6(N^2-1)}{N}\alpha_2v+\tfrac{3(N^2-4)}{4N}\alpha_2^2\,,\\
\beta_p&=p\Big[2(N_1^2+1)a+\tfrac{2(2N_1^2-3)}{N_1}b+4(N\NN+1)u+4(N+\NN)v+4p-6N_1\alpha_1-\tfrac{3(N^2-1)}{N}\alpha_2\Big]\,.
\end{aligned}
\end{equation}
The structure of the $\beta$-functions is simple. The terms quadratic in the quartic couplings are positive and grow with the multiplicity of the fields in the loop ($N_1^2$ for the adjoint, $N\NN$ for the heat sink). The terms linear in the gauge couplings $\alpha_i$ are negative and drive the quartic couplings down, and the terms quadratic in the gauge couplings are positive and source them. Complete asymptotic freedom is the balance between the three. The portal enters the two sectors only through $p^2$, and its own $\beta$-function is proportional to $p$: a portal that vanishes at one scale vanishes at all scales, and the sign of $p$ is a property of the trajectory. The thermal masses, from Eq. \eqref{eq:Pi}, are
\begin{equation}\label{eq:mTA}
\begin{aligned}
\frac{m_\Sigma^2}{16\pi^2T^2}&=\frac{N_1^2+1}{12}a+\frac{2N_1^2-3}{12N_1}b+\frac{N\NN}{12}p+\frac{N_1}{4}\alpha_1\,,\\
\frac{m_P^2}{16\pi^2T^2}&=\frac{N\NN+1}{6}u+\frac{N+\NN}{6}v+\frac{N_1^2-1}{24}p+\frac{N^2-1}{8N}\alpha_2 \,.
\end{aligned}
\end{equation}
For a potential bounded from below, the terms in $a$, $b$ and $\alpha_1$ add up to a positive contribution (Sec.~\ref{sec:alone}). The portal term is negative for $p<0$ and is weighted by the multiplicity $N\NN$ of the heat sink, as Eq.~(\ref{eq:sinkmasses}) anticipates. On the fixed flow, we use the 't~Hooft rescalings already used in \cite{Bajc:2020gpa,Bajc:2026ppk}, which are
\begin{equation}\label{eq:tHA}
\alpha_1=\frac{\tilde\alpha_1}{N_1t}\,,\quad \alpha_2=\frac{\tilde\alpha_2}{Nt}\,,\quad a=\frac{\tilde a}{N_1^2t}\,,\quad b=\frac{\tilde b}{N_1t}\,,\quad u=\frac{\tilde u}{N\NN t}\,,\quad v=\frac{\tilde v}{Nt}\,,\quad p=\frac{\tilde p}{N_1\sqrt{N\NN}\,t}\,.
\end{equation}
The gauge constants are fixed by Eq.~(\ref{eq:b0A}), $\tilde\alpha_1=N_1/(2\beta_{0,1})$ and $\tilde\alpha_2=N/(2\beta_{0,2})$, and with Dirac fundamentals $\tilde\alpha_1\le3N_1$. In the above variables, the finite $N$ dimensionless thermal masses of Eq.~(\ref{eq:muhat}) are\footnote{We note that for $\NN=1$ the heat sink is a single fundamental, and the terms of $\bar m_P^2$ from its own sector coincide with Eq.~(2.14) of \cite{Bajc:2026ppk}, with $\tilde\lambda_2=2(\tilde u+\tilde v)$.}
\begin{equation}\label{eq:muA}
\begin{aligned}
\bar m_\Sigma^2&=2\Big(1+\frac1{N_1^2}\Big)\tilde a+2\Big(2-\frac3{N_1^2}\Big)\tilde b+\frac{2\sqrt{N\NN}}{N_1}\,\tilde p+6\tilde\alpha_1\,,\\
\bar m_P^2&=4\Big(1+\frac1{N\NN}\Big)\tilde u+4\Big(1+\frac{\NN}{N}\Big)\tilde v+\frac{N_1^2-1}{N_1\sqrt{N\NN}}\,\tilde p+3\Big(1-\frac1{N^2}\Big)\tilde\alpha_2\,.
\end{aligned}
\end{equation}

\subsection{Model B: two adjoints}\label{sec:modelB}
The second model we consider has gauge group $SU(N_1)\times SU(N_2)$ with a real adjoint $\Sigma_i$ ($i=1, \ 2$) of each factor, $n_i=N_i^2-1$ real components, Dirac fundamentals $N_{f1},N_{f2}$, and the $\mathbb Z_2$ global symmetries $\Sigma_i\to-\Sigma_i$. The matter content of this model is summarised in Table~\ref{tab:fieldsB}.

\begin{table}[h]
\centering\small
\begin{tabular}{lcccc}
\toprule
field & $SU(N_1)$ & $SU(N_2)$ & global & degrees of freedom\\
\midrule
$\Sigma_1=\Sigma_1^AT^A$ & adjoint & 1 & $\mathbb Z_2:\ \Sigma_1\to-\Sigma_1$ & $N_1^2-1$ real scalars\\
$\Sigma_2=\Sigma_2^AT^A$ & 1 & adjoint & $\mathbb Z_2:\ \Sigma_2\to-\Sigma_2$ & $N_2^2-1$ real scalars\\
$\psi_1$ ($N_{f1}$ Dirac) & $\square$ & 1 & $U(N_{f1})$ & $2N_1N_{f1}$ Weyl fermions\\
$\psi_2$ ($N_{f2}$ Dirac) & 1 & $\square$ & $U(N_{f2})$ & $2N_2N_{f2}$ Weyl fermions\\
\bottomrule
\end{tabular}
\caption{Field content of Model~B. Both adjoints are Hermitian traceless matrices with real components; the two $\mathbb Z_2$ symmetries forbid the cubic invariants and the Yukawa couplings $\bar\psi_i\Sigma_i\psi_i$. The ordered adjoint is $\Sigma_1$, the heat sink $\Sigma_2$.}
\label{tab:fieldsB}
\end{table}

The potential we consider is\footnote{Comparing with the potential (2.83) of \cite{Bajc:2020gpa}, the couplings map as $\lambda_i'=64\pi^2b_i$, $\lambda_i=64\pi^2a_i$, $\lambda=-32\pi^2p$.}
\begin{equation}\label{eq:VB}
\mathcal V_B=a_1(\Tr\Sigma_1^2)^2+b_1\Tr\Sigma_1^4+a_2(\Tr\Sigma_2^2)^2+b_2\Tr\Sigma_2^4+p\,\Tr\Sigma_1^2\,\Tr\Sigma_2^2 \,,
\end{equation}
Both one-loop gauge coefficients are $\beta_{0,i}=\tfrac72N_i-\tfrac23N_{fi}$, and the $\beta$-functions of the quartic couplings, $\beta_{a_i}=da_i/dt$ (and likewise for $b_i$ and $p$), are
\begin{equation}\label{eq:beta1B} 
\begin{aligned}
\beta_{a_i}&=2(N_i^2+7)a_i^2+\tfrac{4(2N_i^2-3)}{N_i}a_ib_i+\tfrac{6(N_i^2+3)}{N_i^2}b_i^2-12N_i\alpha_ia_i+9\alpha_i^2+\tfrac{N_j^2-1}{2}p^2\,,\\
\beta_{b_i}&=24a_ib_i+\tfrac{4(N_i^2-9)}{N_i}b_i^2-12N_i\alpha_ib_i+3N_i\alpha_i^2\,,\qquad(j\ne i)\\
\beta_p&=p\Big[\textstyle\sum_{i=1,2}\big(2(N_i^2+1)a_i+\tfrac{2(2N_i^2-3)}{N_i}b_i-6N_i\alpha_i\big)+4p\Big]\,.
\end{aligned}
\end{equation}
We notice these are two copies of the adjoint sector of Model~A, each fed by the portal through $\tfrac12(N_j^2-1)p^2$. The thermal masses, from Eq. \eqref{eq:Pi}, are
\begin{equation}\label{eq:mTB}
\frac{m_{\Sigma_i}^2}{16\pi^2T^2}=\frac{N_i^2+1}{12}a_i+\frac{2N_i^2-3}{12N_i}b_i+\frac{N_j^2-1}{24}p+\frac{N_i}{4}\alpha_i \,.
\end{equation}
On the fixed flow we use the same 't~Hooft rescalings, as in \cite{Bajc:2020gpa}\footnote{These couplings differ from the ones in \cite{Bajc:2020gpa} only through the normalisation of the potential, $\tilde\lambda_i'=4\tilde b_i$, $\tilde\lambda_i=4\tilde a_i$ and $\tilde\lambda=-2\tilde p$.},
\begin{equation}\label{eq:tHB}
\alpha_i=\frac{\tilde\alpha_i}{N_it}\,,\qquad a_i=\frac{\tilde a_i}{N_i^2t}\,,\qquad b_i=\frac{\tilde b_i}{N_it}\,,\qquad p=\frac{\tilde p}{N_1N_2t}\,,
\end{equation}
Again, the gauge constants are $\tilde\alpha_i=N_i/(2\beta_{0,i})$. The dimensionless thermal masses at finite $N$ are then\footnote{In the Veneziano limit, the corresponding fixed-flow equations reduce term by term to Eqs.~(C.69)--(C.73) of Ref.~\cite{Bajc:2020gpa}, and $2\bar m_{\Sigma_i}^2$ reduces to Eq.~(C.75) of the same reference.}
\begin{equation}\label{eq:muB}
\bar m_{\Sigma_i}^2=2\Big(1+\frac1{N_i^2}\Big)\tilde a_i+2\Big(2-\frac3{N_i^2}\Big)\tilde b_i+\frac{N_j^2-1}{N_1N_2}\,\tilde p+6\tilde\alpha_i\,.
\end{equation}
Model~B has one more feature than Model~A: by symmetry, either adjoint could be the ordered one (Sec.~\ref{sec:sink} however shows that never both do).

\subsubsection{Symmetry non-restoration at NLO}
\label{subsubsec:modelB_NLO}
\begin{figure}[t!]
\centering
\includegraphics[width=0.7\textwidth]{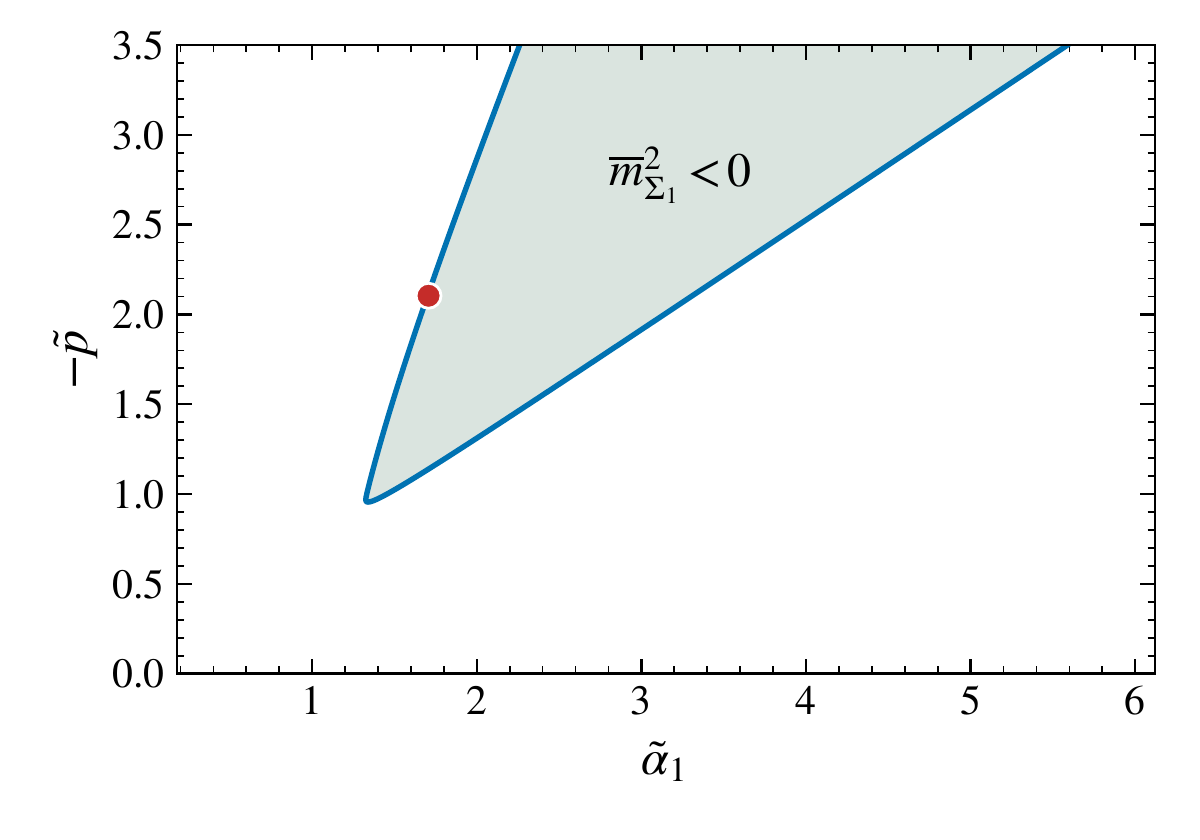}
\caption{Region of the $(\tilde\alpha_1,-\tilde p)$ plane where the squared thermal mass $\bar{m}^2_{\Sigma_1}$ at order $\mathcal{O}(1/N^2_2)$ is negative in Model~B. Every point of the shaded region is a fixed flow; on its left boundary the leading-order solution ceases to be real. The red dot is the benchmark of Ref.~\cite{Bajc:2020gpa}. Here, we chose $N_2/N_1=16$ and $N_2=1000$ (the ratio is treated as continuous). The corrections are computed with $\tilde\alpha_1^{(2)}=\tilde p^{(2)}=0$.}
\label{fig:mu1_B}
\end{figure}

In \cite{Bajc:2020gpa} this model was proven to exhibit symmetry non-restoration in the Veneziano limit, i.e. in the infinite-$N$ case. The analysis can be extended (as done in \cite{Bajc:2026ppk}) to next-to-leading order (NLO) in the large-$N$ expansion, to examine whether the ordered region persists at this order. To do this, we proceed perturbatively. Looking at the fixed-flow equations after the rescaling in Eq. \eqref{eq:tHB}, we have, with $i=1,2$ and $j\neq i$, 
\begin{align}\label{eq:RGEsB}
0 &= \tilde a_i + 2\Big(1+\frac{7}{N_i^2}\Big)\tilde a_i^2
     + 4\Big(2-\frac{3}{N_i^2}\Big)\tilde a_i\tilde b_i
     + 6\Big(1+\frac{3}{N_i^2}\Big)\tilde b_i^2
     - 12\tilde\alpha_i\tilde a_i + 9\tilde\alpha_i^2
     + \frac12\Big(1-\frac{1}{N_j^2}\Big)\tilde p^{\,2} ,\\
0 &= \tilde b_i + \frac{24}{N_i^2}\,\tilde a_i\tilde b_i
     + 4\Big(1-\frac{9}{N_i^2}\Big)\tilde b_i^2
     - 12\tilde\alpha_i\tilde b_i + 3\tilde\alpha_i^2 ,\label{eq:ffB-b}\\
0 &= 1 + \sum_{i=1,2}\Big[2\Big(1+\frac{1}{N_i^2}\Big)\tilde a_i
     + 2\Big(2-\frac{3}{N_i^2}\Big)\tilde b_i - 6\tilde\alpha_i\Big]
     + \frac{4\tilde p}{N_1N_2} ,\label{eq:ffB-p}
\end{align}
where the last equation is the portal equation divided by $\tilde p\neq0$. We take $N_1,N_2\to\infty$ at fixed $N_2/N_1$, with the ratios $N_{fi}/N_i$ approaching fixed values. The first corrections to Eqs.~\eqref{eq:RGEsB} are of order $1/N_2^2$, so we expand each rescaled coupling as
\begin{equation}\label{eq:coupling_splitting}
    X=X^{(0)}+\frac{X^{(2)}}{N_2^2}+\mathcal O(N_2^{-4})\,,\qquad X\in\{\tilde\alpha_i,\tilde a_i,\tilde b_i,\tilde p\}\,,
\end{equation}
where $X^{(0)}$ is the solution of Ref.~\cite{Bajc:2020gpa}. The corrections $X^{(2)}$ are determined once two of them are fixed, and we choose $\tilde\alpha_1^{(2)}=\tilde p^{(2)}=0$; the two fermion-to-colour ratios then differ at order $1/N_2^2$ (Appendix~\ref{sec:modelB-largeN}). Figure~\ref{fig:mu1_B} shows the region of the $(\tilde\alpha_1,-\tilde p)$ plane in which $\bar m^2_{\Sigma_1}<0$ with these corrections included. The ordered region persists beyond the Veneziano limit, as the exact solutions at finite $N$ of Appendix~\ref{app:family} confirm.

\subsection{Existence of infinite heat order}\label{sec:existence}
We now determine the conditions under which Models~A and B exhibit infinite heat order. We first consider the ordered sector in isolation and then derive a lower bound on the size of the heat sink required for symmetry breaking. Details are given in Appendix~\ref{app:nogo}.

Consider the sector that orders, made of $\Sigma$, the $SU(N_1)$ gauge field and the
fermions $\psi_1$, decoupled from the heat sink, i.e. setting $p=0$. Asymptotic freedom of $SU(N)$
gauge theories with adjoint scalars was studied in
Refs.~\cite{Cheng:1973nv,Einhorn:2017jbs}. This sector is the same in Models~A and B,
and we write its quartic couplings as in Model~A, i.e.\ $a$ and $b$ (they are $a_1$
and $b_1$ in Model~B). The fermions have no Yukawa coupling to $\Sigma$ and enter only
through the gauge coefficient $\beta_{0,1}$, which fixes
$\tilde\alpha_1=N_1/(2\beta_{0,1})$. For $N_1\le5$, which includes the $SU(2)$ triplet
of the 't~Hooft--Polyakov model, no bounded fixed flow exists for any fermion content.
For $N_1\ge6$ one exists only if $\tilde\alpha_1$ exceeds a threshold
$\tilde\alpha_1^{\min}(N_1)$ (see Table~\ref{tab:thr} and Fig. \ref{fig:thr}), which decreases from $21.5$ at
$N_1=6$ to $\approx 1.18$ at large $N_1$, where the fixed-flow equations of this sector reduce
to the Veneziano limit ones\footnote{Eqs.~(C.69) and (C.72) of Ref.~\cite{Bajc:2020gpa} at vanishing portal.}. Without
fermions, we have $\beta_{0,1}=\tfrac72N_1$ and $\tilde\alpha_1=1/7$, far below the threshold,
so no bounded fixed flow exists for any $N_1$. Dirac fundamentals lower $\beta_{0,1}$
and raise $\tilde\alpha_1$, so that the threshold is reached from $N_1=7$ on, for the
values of $N_{f1}$ listed in Table~\ref{tab:thr}. Without the portal, the thermal mass of $\Sigma$ is always positive, as Eq.~(\ref{eq:avg})
requires, and the symmetry is restored: in fact, on every bounded fixed flow, $\bar m_\Sigma^2/\tilde\alpha_1$ decreases with $N_1$, from $10.2$ at $N_1=7$ to
$9.87$ at $N_1=12$, approaching $9.74$ at large $N_1$, so that
$\bar m_\Sigma^2\ge9.74\,\tilde\alpha_1$ for every $N_1$. Every bounded fixed flow
is found to have $\tilde b>0$, which fixes the direction in which $\Sigma$ condenses once the portal
makes its thermal mass negative: $SU(N_1)$ is then broken to $S(U(k)\times U(N_1-k))$
with $k=\lceil N_1/2\rceil$ (see Sec.~\ref{sec:breaking}).

\begin{table}[t]
\centering\small
\begin{tabular}{ccccc}
\toprule
$N_1$ & $\tilde\alpha_1^{\min}$ & $\max\tilde\alpha_1$ (Dirac fund.) & admissible $N_{f1}$ & $\min\bar m_\Sigma^2/\tilde\alpha_1$ ($\tilde p=0$)\\
\midrule
4, 5 & none & & & \\
6 & 21.51 & 9 & none & 10.7\\
7 & 4.037 & 7 & 36 & 10.2\\
8 & 2.615 & 6 & 40, 41 & 10.1\\
9 & 2.098 & 27 & 45, 46, 47 & 10.0\\
10 & 1.834 & 15 & 49, \dots, 52 & 9.94\\
12 & 1.573 & 9 & 58, \dots, 62 & 9.87\\
\bottomrule
\end{tabular}
\caption{Onset of a bounded fixed flow in the sector of $\Sigma$ at $p=0$, as a function of $N_1$ and of the gauge fixed-flow value $\tilde\alpha_1=N_1/(2\beta_{0,1})$. The column $\min\bar m_\Sigma^2/\tilde\alpha_1$ is the infimum over $\tilde\alpha_1$, approached as $\tilde\alpha_1\to\infty$ (at threshold the ratio is larger). These results are common to Models A and B.}
\label{tab:thr}
\end{table}

\begin{figure}[t!]
\centering
\includegraphics[width=0.7\textwidth]{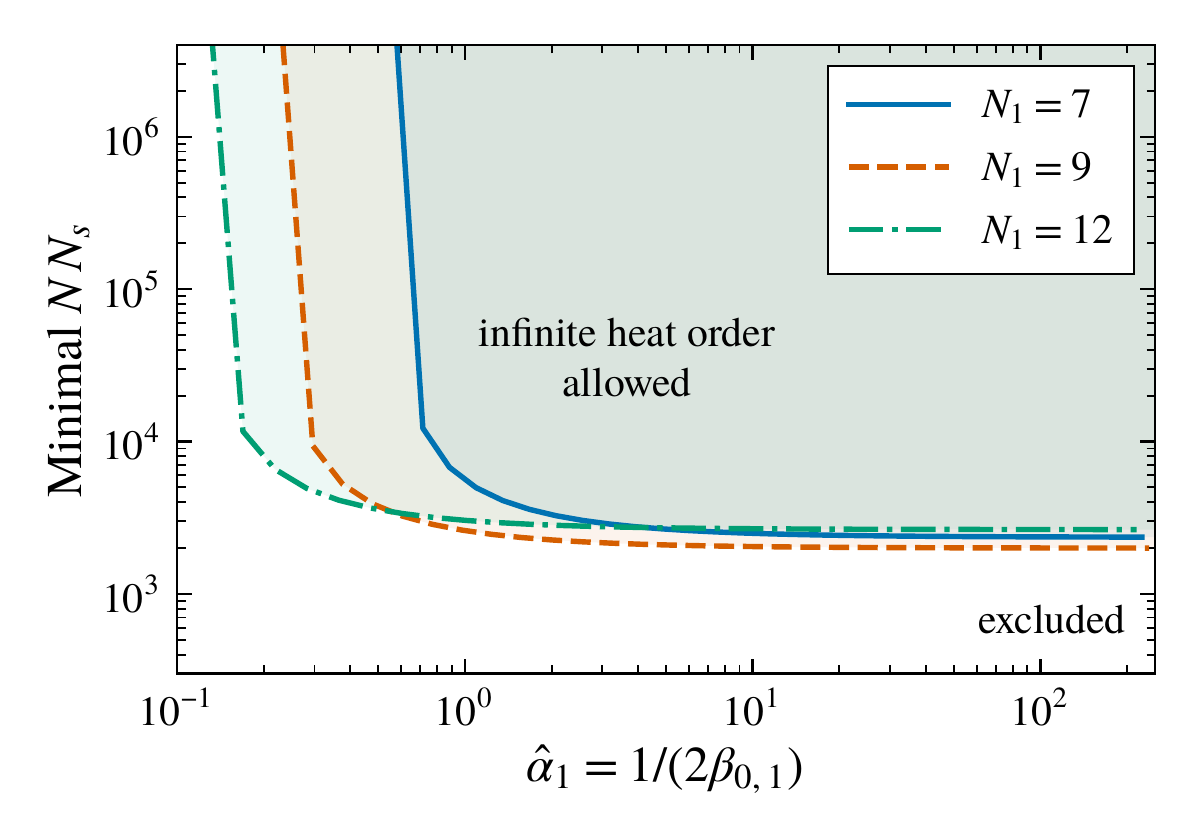}
\caption{Region of infinite heat order allowed by the bound of Eq.~(\ref{eq:n2bound}) for $N_1=7$, $9$ and $12$, as a function of $\hat\alpha_1=\tilde\alpha_1/N_1$. The heat sink is given as the number $N\NN=n_{\rm sink}/2$ of complex fundamentals of Model~A; for Model~B read $N_2^2-1=2N\NN$. Below each curve infinite heat order is excluded; above it, it is allowed by the bound, which is necessary but not sufficient. With Dirac fundamentals $\hat\alpha_1\le1$, $3$ and $\tfrac34$ for $N_1=7$, $9$ and $12$.}
\label{fig:heatsink}
\end{figure}

A negative portal makes the thermal mass of $\Sigma$ negative only if the heat sink is large. We can in fact write the thermal mass of $\Sigma$ as $\bar m_\Sigma^2=\bar m_{\Sigma,\rm self}^2+n_{\rm sink}\hat p$, where $\bar m^2_{\Sigma,\rm self}$ collects the terms of Eqs.~(\ref{eq:muA}) and (\ref{eq:muB}) without the portal, $\hat p=tp$, and $n_{\rm sink}=2N\NN$ or $N_2^2-1$ (respectively for Model A and B) is the number of real components of the heat sink. At fixed $N_1$ and $\tilde\alpha_1$, the heat sink enters the fixed-flow equations of the quartic couplings of $\Sigma$ only through the combination $s\equiv n_{\rm sink}\hat p^2$: each of its $n_{\rm sink}$ real components contributes the same term proportional to $\hat p^2$, and their sum is the term $\tfrac12n_{\rm sink}p^2$ in $\beta_a$. For a negative portal, $\bar m_\Sigma^2<0$ requires $n_{\rm sink}|\hat p|>\bar m^2_{\Sigma,\rm self}(s)$. Squaring and using $n_{\rm sink}^2\hat p^2=n_{\rm sink}\,s$ gives
\begin{equation}\label{eq:n2bound}
n_{\rm sink}>\min_s\ \frac{\big[\bar m^2_{\Sigma,\rm self}(s)\big]^2}{s}\,,
\end{equation}
where the minimum runs over $s>0$ and over the bounded fixed flows of the sector of $\Sigma$ at each $s$. We refer to Appendix \ref{app:sink} for details. The right-hand side therefore depends only on $(N_1,\tilde\alpha_1)$ and is the same for both models (Fig.~\ref{fig:heatsink}). At the largest $\tilde\alpha_1$ that Dirac fundamentals allow, the heat sink needs more than $4334$ real components for $N_1=9$ and $4898$ for $N_1=10$, against $80$ and $99$ for $\Sigma$\footnote{It must be this large because $\bar m^2_{\Sigma,\rm self}$ is of order $\tilde\alpha_1$, while the stability condition of Eq.~(\ref{eq:bounded}) keeps the portal small.}. In Fig. \ref{fig:heatsink} we show the region of infinite heat order allowed by the bound of Eq.~(\ref{eq:n2bound}) for some chosen values of $N_1$.

Since all couplings vanish logarithmically, higher-loop and higher-order thermal corrections to $\bar m_\Sigma^2$ are suppressed by powers of $t^{-1/2}$, so the sign of $\bar m_\Sigma^2$, and with it infinite heat order, is fixed as $T\to\infty$.

\subsection{Symmetry breaking}\label{sec:breaking}
Once the portal makes the thermal mass of $\Sigma$ negative, $\Sigma$ condenses, and the direction of the condensate decides the unbroken group and hence the defects. The heat sink stays at the origin (Sec.~\ref{sec:sink}), and the thermal potential of $\Sigma$ is $m_\Sigma^2\Tr\Sigma^2+16\pi^2\big[a(\Tr\Sigma^2)^2+b\Tr\Sigma^4\big]$. We can use a gauge rotation to bring $\Sigma$ to ${\rm diag}(\lambda_1,\dots,\lambda_{N_1})$ with $\sum_i\lambda_i=0$, where $\lambda_i$, $i=1,\dots,N_1$, are the real eigenvalues of $\Sigma$ (not to be confused with the quartic couplings $\lambda_k$ of Sec.~\ref{sec:ff}). The quartic potential depends on the eigenvalues only through one ratio $r$ \cite{Li:1973mq},
\begin{equation}\label{eq:rdefmain}
a(\Tr\Sigma^2)^2+b\Tr\Sigma^4=(a+b\,r)(\Tr\Sigma^2)^2\,,\qquad r\equiv\frac{\Tr\Sigma^4}{(\Tr\Sigma^2)^2}=\frac{\sum_i\lambda_i^4}{\big(\sum_i\lambda_i^2\big)^2}\,.
\end{equation}
For $m_\Sigma^2<0$ and fixed $r$ the potential is minimised at $\Tr\Sigma^2=-m_\Sigma^2/[32\pi^2(a+br)]$, where it equals $-m_\Sigma^4/[64\pi^2(a+br)]$. The deepest minimum is therefore in the direction with the smallest $a+br$ (i.e. the smallest $r$ for $b>0$ and the largest $r$ for $b<0$).

The extreme values of $r$ over traceless spectra were determined in Refs.~\cite{Li:1973mq,Ruegg:1980gf}. Extremising $\sum_i\lambda_i^4$ at fixed $\sum_i\lambda_i=0$ and\footnote{Since $r$ does not change under $\lambda_i\to c\lambda_i$, we can arbitrarily fix the sum $\sum_i\lambda_i^2$.} $\sum_i\lambda_i^2=1$ with Lagrange multipliers shows that all eigenvalues obey the same cubic equation, so an extremum has at most three distinct eigenvalues; those with three are saddle points, and the minimum and maximum have two. Among the two-valued spectra, $r$ takes its largest value $r_{\max}$ for one isolated eigenvalue, while it becomes the smallest, $r_{\min}$, for the most even split. The quartic potential of $\Sigma$ is strictly positive away from the origin if and only if $q_1\equiv\min(a+br_{\min},a+br_{\max})>0$.

The symmetry breaking pattern is determined as follows. The unbroken group is made of the matrices $U\in SU(N_1)$ such that $U\langle\Sigma\rangle U^\dagger = \langle\Sigma\rangle$, i.e. $[U,\langle\Sigma\rangle]=0$. At the minimum, the condensate has two distinct eigenvalues $\lambda_1$ and $\lambda_2$, with multiplicities $k$ and $N_1-k$, respectively. In a basis in which it is diagonal,
\begin{equation}
    \langle\Sigma\rangle=\begin{pmatrix}
        \lambda_1\mathbf 1_k & 0 \\
        0 & \lambda_2\mathbf 1_{N_1-k}
    \end{pmatrix} \ ,\qquad k\lambda_1+(N_1-k)\lambda_2=0\ ,
\end{equation}
where $\mathbf 1_n$ is the $n\times n$ identity matrix. Since $\lambda_1\neq\lambda_2$, a matrix $U$ that commutes with $\langle\Sigma\rangle$ must preserve the two eigenspaces, so it is block diagonal,
\begin{equation}
    U=\begin{pmatrix}
        U_k & 0 \\
        0 & U_{N_1-k}
    \end{pmatrix} \ , \qquad \text{det}U_k \text{det}U_{N_1-k}=1 \ , 
\end{equation}
i.e. $U\in S(U(k)\times U(N_1-k))$. Hence the symmetry breaking pattern is
\begin{equation}\label{eq:pattern}
b>0:\ SU(N_1)\to S\big(U(\lceil\tfrac{N_1}{2}\rceil)\times U(\lfloor\tfrac{N_1}{2}\rfloor)\big)\,,\qquad
b<0:\ SU(N_1)\to S\big(U(N_1-1)\times U(1)\big)\,,
\end{equation}
where $\lceil N_1/2\rceil$ and $\lfloor N_1/2\rfloor$ denote $N_1/2$ rounded up and down: both equal $N_1/2$ for even $N_1$, and $(N_1\pm1)/2$ for odd $N_1$ ($5$ and $4$ for $SU(9)$). The condensate is
\begin{equation}\label{eq:cond}
\Tr\Sigma^2=-\frac{m_\Sigma^2}{32\pi^2(a+br_{\rm vac})}\,,
\end{equation}
where $r_{\rm vac}$ is the value of $r$ at the minimum, i.e.
\begin{equation}\label{eq:rvac}
b>0:\ \ r_{\rm vac}=r_{\min}=\begin{cases}\dfrac1{N_1}&N_1\ \text{even}\,,\\[2mm]\dfrac{N_1^2+3}{N_1(N_1^2-1)}&N_1\ \text{odd}\,,\end{cases}\qquad
b<0:\ \ r_{\rm vac}=r_{\max}=\frac{N_1^2-3N_1+3}{N_1(N_1-1)}\,.
\end{equation}
For $SU(9)$, $r_{\min}=7/60$ and $r_{\max}=19/24$; for $SU(10)$, $r_{\min}=1/10$ and $r_{\max}=73/90$. On a fixed flow, $m_\Sigma^2/T^2$, $a$ and $b$ all fall as $1/t$ (Sec.~\ref{sec:ff}), so $\Tr\Sigma^2/T^2$ is constant and the condensate grows like $T$.

As stated in Sec.~\ref{sec:existence}, every bounded fixed flow has $b>0$. Hence, up to a gauge rotation
\begin{equation}\label{eq:vevmain}
\langle\Sigma\rangle=c\,{\rm diag}\big((N_1-k)\,\mathbf 1_k,\,-k\,\mathbf 1_{N_1-k}\big)\,,\qquad k=\lceil N_1/2\rceil\,,\qquad N_1k(N_1-k)\,c^2=\Tr\langle\Sigma\rangle^2\,.
\end{equation}
The two eigenvalues are $\lambda_1=(N_1-k)c$ and $\lambda_2=-kc$. The dimension of the unbroken group $S(U(k)\times U(N_1-k))$ is $k^2+(N_1-k)^2-1$, so $2k(N_1-k)$ generators are broken. From $\Tr(D_\mu\Sigma)^2$ with $D_\mu\Sigma=\partial_\mu\Sigma-ig_1[A_\mu,\Sigma]$, the gauge bosons associated with the broken generators acquire the mass $M_V=g_1N_1|c|$, while those of the unbroken group remain massless.

The defects of the ordered phase are fixed by the topology of the unbroken group,
so we now determine its global structure, i.e. whether it contains a $U(1)$ factor
and whether it is connected.\\
$S(U(k)\times U(N_1-k))$ is larger than $SU(k)\times SU(N_1-k)$ by one $U(1)$ factor. This $U(1)$ is generated by the traceless matrix $Q={\rm diag}\big((N_1-k)\,\mathbf 1_k,\,-k\,\mathbf 1_{N_1-k}\big)$, the direction of the condensate itself, $\langle\Sigma\rangle=cQ$. The transformations
\begin{equation}\label{eq:U1}
e^{i\theta Q}={\rm diag}\big(e^{i(N_1-k)\theta}\,\mathbf 1_k,\ e^{-ik\theta}\,\mathbf 1_{N_1-k}\big)\,,\qquad \det e^{i\theta Q}=e^{ik(N_1-k)\theta}\,e^{-ik(N_1-k)\theta}=1\,,
\end{equation}
are block diagonal with unit determinant, so they belong to $S(U(k)\times U(N_1-k))$, and they commute with $\langle\Sigma\rangle$ since $Q$ does. Together with $SU(k)\times SU(N_1-k)$, the transformations \eqref{eq:U1} generate the whole group: hence locally $S(U(k)\times U(N_1-k))$ is the product $SU(k)\times SU(N_1-k)\times U(1)$. Globally, the two differ by a discrete factor, because the elements of the $U(1)$ that are proportional to the identity in each block with unit determinant also belong to $SU(k)\times SU(N_1-k)$, as elements of its centre $\mathbb Z_k\times\mathbb Z_{N_1-k}$. Hence, $S(U(k)\times U(N_1-k))=[SU(k)\times SU(N_1-k)\times U(1)]/\mathbb Z_\ell$, with $\ell$ the least common multiple of $k$ and $N_1-k$: $\mathbb Z_{20}$ for $SU(9)$ and $\mathbb Z_5$ for $SU(10)$. The group is connected, and there are no further discrete factors.

The sign symmetry $\Sigma\to-\Sigma$ maps $\langle\Sigma\rangle$ to $-\langle\Sigma\rangle$, whose eigenvalues are $-\lambda_1$ with multiplicity $k$ and $-\lambda_2$ with multiplicity $N_1-k$. A gauge transformation $\Sigma\to w\Sigma w^\dagger$ preserves the eigenvalues and their multiplicities. For odd $N_1$, $k\neq N_1-k$, the positive eigenvalue of $-\langle\Sigma\rangle$ has a different multiplicity from that of $\langle\Sigma\rangle$: no gauge transformation relates the two, and the $\mathbb Z_2$ is broken. \\
 For even $N_1$, $k=N_1/2$ and $\langle\Sigma\rangle=\lambda_1\,{\rm diag}(\mathbf 1_k,-\mathbf 1_k)$. Now, the block exchange
\begin{equation}\label{eq:wswap}
w=\begin{pmatrix}0&\mathbf 1_k\\-\mathbf 1_k&0\end{pmatrix}\,,\qquad w^\dagger w=\mathbf 1\,,\qquad \det w=(-1)^k\det(-\mathbf 1_k)=1\,,
\end{equation}
is an element of $SU(N_1)$, and
\begin{equation}
w\,\langle\Sigma\rangle\,w^\dagger=\begin{pmatrix}0&\mathbf 1_k\\-\mathbf 1_k&0\end{pmatrix}\begin{pmatrix}\lambda_1\mathbf 1_k&0\\0&-\lambda_1\mathbf 1_k\end{pmatrix}\begin{pmatrix}0&-\mathbf 1_k\\\mathbf 1_k&0\end{pmatrix}=\begin{pmatrix}-\lambda_1\mathbf 1_k&0\\0&\lambda_1\mathbf 1_k\end{pmatrix}=-\langle\Sigma\rangle\,.
\end{equation}
The combination of $\Sigma\to-\Sigma$ with this gauge transformation, $\Sigma\to-w\Sigma w^\dagger$, therefore leaves $\langle\Sigma\rangle$ invariant, and for even $N_1$ the $\mathbb Z_2$ is unbroken. 

\subsection{Benchmarks}\label{sec:bench}
We choose $SU(9)$ and $SU(10)$ to illustrate the two symmetry-breaking patterns distinguished by the parity of $N_1$. Both support monopoles, while $SU(9)$ supports domain walls for a global $\mathbb Z_2$ and $SU(10)$ admits strings when the discrete symmetry is gauged (Sec.~\ref{sec:classif}). The two benchmarks of Model~A are given in Table~\ref{tab:bench}. Both benchmarks have the largest gauge coupling $\tilde\alpha_1$ that Dirac fundamentals allow for their $N_1$, and a heat sink close to the bound of Eq.~(\ref{eq:n2bound}), with about five thousand real components against $80$ and $99$ for $\Sigma$. The order comes from a near cancellation: for the $SU(9)$ benchmark the self part of $\bar m_\Sigma^2$ is $315.2$ and the portal part $-328.2$. The heat sink stays massive in the ordered phase, as Sec.~\ref{sec:sink} requires, the potential lies well inside the stability region, and the condensate is of order the temperature. The theories of Model~B with the same $\Sigma$ sector, $SU(9)\times SU(74)$ and $SU(10)\times SU(89)$ with an adjoint heat sink, serve as a comparison in Sec.~\ref{sec:defects}. The fixed-flow data of these benchmarks are collected in Table~\ref{tab:benchfull}. These benchmarks have a small one-loop coefficient, $\beta_{0,1}=1/6$ for $SU(9)$ and $1/3$ for $SU(10)$. The two-loop term of Eq.~(\ref{eq:gauge}), with $\beta_{1,1}=9N_1^2-N_{f1}(13N_1/3-1/N_1)$, changes $\alpha_1$ by the relative amount $t_c\ln t/t$, where $t_c=|\beta_{1,1}|/(2\beta_{0,1}^2)\simeq2\times10^4$ for $SU(9)$ and $6\times10^3$ for $SU(10)$. The fixed-flow results used below therefore hold for $t\gg t_c$. Because $\bar m_\Sigma^2$ is a small remainder of its self and portal parts, the first thermal correction, of relative order $t^{-1/2}$, matters up to larger $t$. Estimating it from the cubic term of the high-temperature expansion in the heat-sink loop, it is smaller than $|\bar m_\Sigma^2|$ for $t\gtrsim10^6$ in the two $SU(9)$ benchmarks, and for $t\gtrsim5\times10^7$ and $2\times10^5$ in the $SU(10)$ benchmarks of Models~A and~B, respectively.

\begin{table}[t]
\centering\small
\begin{tabular}{lcc}
\toprule
 & $SU(9)$ benchmark & $SU(10)$ benchmark\\
\midrule
gauge group & $SU(9)\times SU(57)$ & $SU(10)\times SU(56)$\\
heat sink & $\NN=43$ fundamentals & $\NN=46$ fundamentals\\
real components of $\Sigma$, heat sink & $80$, $4902$ & $99$, $5152$\\
Dirac fundamentals $(N_{f1},N_{f2})$ & $(47,302)$ & $(52,296)$\\
ordered phase & $S(U(5)\times U(4))$ & $S(U(5)\times U(5))$\\
$\bar m_\Sigma^2$ & $-12.97$ & $-1.323$\\
$\Tr\Sigma^2/T^2$ & $0.319$ & $0.072$\\
\bottomrule
\end{tabular}
\caption{The two benchmarks of Model~A used in Sec.~\ref{sec:defects}. $\bar m_\Sigma^2$ is the dimensionless thermal mass of $\Sigma$ on the fixed flow, $m_\Sigma^2=16\pi^2T^2\bar m_\Sigma^2/(24t)$, and $\Tr\Sigma^2/T^2$ measures the condensate. The fixed-flow couplings are given in Table~\ref{tab:benchfull}.}
\label{tab:bench}
\end{table}

\section{Topological defects in infinite heat order}
\label{sec:defects}

Topological defects are localised configurations that
an ordered phase supports because its vacuum manifold has
non-trivial homotopy. These include domain walls separating
distinct vacua, strings around which the order parameter winds,
and monopoles for which the order parameter wraps a two-sphere.
In the conventional picture, a symmetry is spontaneously broken
below a critical temperature $T_c$, and defects form as the
field settles into different vacua in different regions of
space \cite{Kibble:1976sj,Zurek:1985qw}. Above $T_c$ the symmetry is restored. Infinite heat
order inverts this picture. The ordered phase persists to
arbitrarily high temperatures, with no symmetry-restoring
transition in the ultraviolet. Consequently, the theory
supports topological defects throughout the high-temperature
phase, with masses, tensions and sizes that evolve with
temperature.
In both models, the heat sink remains in its symmetric phase
(Sec.~\ref{sec:sink}) and therefore contributes no topological
defects. The symmetry-breaking pattern of the ordered sector
determines which defects exist, while the running couplings
govern their temperature dependence.

\subsection{Classification}
\label{sec:classif}

Let $G$ be the symmetry group acting on the order parameter
and $H\subset G$ the subgroup that leaves the vacuum invariant.
The vacuum manifold is $\mathcal M=G/H$. The codimension $d$ is the
number of spatial directions transverse to the defect: in three
spatial dimensions, $d=1,2,3$ for domain walls, strings and
monopoles, respectively. A defect of codimension $d$ is classified by
the homotopy group $\pi_{d-1}(\mathcal M)$ \cite{Kibble:1976sj}. Domain
walls correspond to disconnected components of the vacuum
manifold, strings to non-contractible loops and monopoles to
non-contractible two-spheres.

For a connected and simply connected gauge group $G_1$,
spontaneously broken to a subgroup $H_1$, the long exact
homotopy sequence associated with the fibration
$H_1\to G_1\to G_1/H_1$ gives
\begin{equation}\label{eq:homotopy}
    \pi_2(G_1/H_1)\simeq\pi_1(H_1)\,,
    \qquad
    \pi_1(G_1/H_1)\simeq\pi_0(H_1)\,.
\end{equation}
Complete asymptotic freedom excludes interacting Abelian
gauge factors in the ultraviolet. An unbroken $U(1)$ gauge
symmetry must therefore emerge from the spontaneous breaking
of a non-Abelian gauge group.
In both models, the adjoint condensate breaks the gauge
symmetry according to (Sec.~\ref{sec:breaking})
\begin{equation}
    G_1=SU(N_1)\longrightarrow
    H_1=S\big(U(k)\times U(N_1-k)\big)\,,
    \qquad
    k=\left\lceil\frac{N_1}{2}\right\rceil\,.
\end{equation}
The unbroken gauge group is connected and has fundamental
group $\mathbb Z$. Consequently,
\begin{equation}
    \pi_2(G_1/H_1)=\mathbb Z\,,
    \qquad
    \pi_1(G_1/H_1)=0\,.
\end{equation}
The ordered phase therefore supports 't~Hooft--Polyakov
monopoles \cite{tHooft:1974kcl,Polyakov:1974ek} for every
$N_1$; monopoles with a non-Abelian unbroken group are
discussed in Refs.~\cite{Goddard:1976qe,Weinberg:1979zt,Weinberg:1982ev}.
\begin{table}[t!]
\centering
\small
\begin{tabularx}{\textwidth}{@{}l l X@{}}
\toprule
Defect & Topological origin & Condition \\
\midrule
Monopole
& $\pi_2(\mathcal M)=\mathbb Z$
& All $N_1$ \\[4pt]

Domain wall
& $\pi_0(\mathcal M)=\mathbb Z_2$
& Odd $N_1$, global $\mathbb Z_2$ \\[4pt]

Alice string
& Discrete gauge flux
& Even $N_1$, gauged internal $\mathbb Z_2$ \\
\bottomrule
\end{tabularx}
\caption{Classification of the topological defects supported
by the adjoint ordered phase of Models~A and B for the bounded
fixed flows with $b>0$. The internal $\mathbb Z_2$ is $\Sigma\to-\Sigma$ acting on $\Sigma$ alone (Sec.~\ref{sec:modelA}).}
\label{tab:classif}
\end{table}
The existence of domain walls depends on the global
$\mathbb Z_2$ symmetry, $\Sigma\to-\Sigma$. For odd $N_1$,
the vacua $\langle\Sigma\rangle$ and $-\langle\Sigma\rangle$
are gauge inequivalent and the $\mathbb Z_2$ symmetry is
spontaneously broken. The vacuum manifold has two disconnected
components, $\pi_0(\mathcal M)=\mathbb Z_2$, and supports
domain walls \cite{Zeldovich:1974uw}. Walls of an adjoint
scalar with $SU(N)\times\mathbb Z_2$ symmetry and odd $N$ were
studied in
Refs.~\cite{Pogosian:2000xv,Vachaspati:2001pw,Pogosian:2001fm}.
For even $N_1$, the
two vacua are gauge equivalent and the $\mathbb Z_2$
symmetry remains unbroken. In gauge-invariant terms, for odd $N_1$ the ordered phase is distinguished from the symmetric one by the order parameter $\langle\Tr\Sigma^3\rangle\neq0$ of the global $\mathbb Z_2$. For even $N_1$ this quantity vanishes, and the order is that of the Higgs regime at weak coupling. Since $\pi_1(G_1/H_1)=0$, the breaking of $SU(N_1)$ alone does not
produce topological strings. The situation changes if we also gauge
the discrete $\mathbb Z_2$
symmetry~\cite{Krauss:1988zc,Alford:1988sj,Preskill:1990bm}: for even
$N_1$ this allows strings around which the condensate returns to its
initial value up to a discrete gauge transformation. Gauging
the internal $\mathbb Z_2$ symmetry $\Sigma\to-\Sigma$
(Sec.~\ref{sec:modelA}) gives rise to Alice
strings \cite{Kiskis:1978ed,Schwarz:1982ec,Alford:1990mk,Bucher:1991qhl,Benson:2004ue,Nitta:2020ggi},
around which a particle charged under the unbroken $U(1)$ returns with the opposite charge. Gauging
charge conjugation \cite{Kiskis:1978ed,Arias-Tamargo:2019jyh} instead gives rise
to $\mathbb Z_2$ flux
strings that do not conjugate the $U(1)$ charge, although
their holonomy still exchanges the two $U(N_1/2)$ blocks of
the unbroken group. We discuss the distinction between
these two possibilities in Sec.~\ref{sec:strings}.
For odd $N_1$ no element of $SU(N_1)$ maps
$\langle\Sigma\rangle$ to $-\langle\Sigma\rangle$, so a gauged
$\mathbb Z_2$ is spontaneously broken: its flux line is then
the boundary of a domain wall \cite{Kibble:1982dd}, and the
walls are no longer topologically stable.
Table~\ref{tab:classif} summarises the topological defects
supported by the adjoint ordered phase of Models~A and B.

\subsection{Universal scaling of the defects}
\label{sec:scaling}

In theories with infinite heat order the condensate grows
linearly with temperature while the couplings decrease
logarithmically. Together these fix how the sizes, masses and
tensions of the defects depend on temperature, independently
of the details of the model.

Along the fixed flow (Sec.~\ref{sec:ff}), the symmetry-breaking
scale $v$, gauge coupling $g$ and quartic coupling $\lambda$
scale as
\begin{equation}
    v\sim T\,,\qquad
    g^2\sim\lambda\sim\frac{1}{t}\,,
    \qquad t=\ln\frac{T}{\Lambda}\,.
\end{equation}
The characteristic size of a defect is determined by the
inverse masses of the scalar and massive gauge boson
excitations,
\begin{equation}\label{eq:defsize}
    R\sim\frac{1}{gv}
    \sim\frac{1}{\sqrt{\lambda}\,v}
    \sim\frac{\sqrt t}{T}\,.
\end{equation}
The gradient and potential contributions to the energy
density $\mathcal E$, relative to the homogeneous vacuum, are
therefore of the same order,
\begin{equation}
    \mathcal E\sim\frac{v^2}{R^2}
    \sim\lambda v^4
    \sim\frac{T^4}{t}\,.
\end{equation}
For gauge defects, the gauge field contribution,
$\mathcal E_{\rm gauge}\sim1/(g^2R^4)$, has the same
temperature dependence.

The temperature dependence of the defect energy now follows
from the number of spatial dimensions over which the energy
density is integrated. A monopole carries energy in a volume
$R^3$, a string over a cross-sectional area $R^2$ and a
domain wall across a thickness $R$. We therefore obtain
\begin{equation}\label{eq:defscaling}
    M_{\rm mon}\sim\mathcal E R^3\sim T\sqrt t\,,
    \qquad
    \mu_{\rm str}\sim\mathcal E R^2\sim T^2\,,
    \qquad
    \sigma_{\rm wall}\sim\mathcal E R\sim\frac{T^3}{\sqrt t}\,.
\end{equation}

The temperature dependence is universal, provided no additional
physical scale enters the defect solution: it is fixed by the
codimension of the defect, and the symmetry-breaking pattern and field
content determine only the numerical coefficients. For Alice strings
the $T^2$ scaling is that of the tension due to the adjoint scalar and
gauge fields, which is the whole tension for an exact $\mathbb Z_2$
(Sec.~\ref{sec:strings}).
Interestingly, the monopole mass and domain wall tension
receive opposite logarithmic corrections to their naive
dimensional scaling, while the string tension receives none.
The core radius is set by the vector and scalar masses,
$R\sim1/(gT)$, so that $RT\sim\sqrt t$: the defects are wider
than the thermal wavelength $1/T$ by a factor $1/g$, which
justifies a classical treatment of their profiles within the
three-dimensional effective theory of the static modes
\cite{Ginsparg:1980ef,Appelquist:1981vg}. Moreover,
$M_{\rm mon}/T\sim\sqrt t$ grows with temperature, whereas in
conventional symmetry breaking it decreases towards the
transition.

For the explicit calculation of the defect profiles in
Models~A and B, it is convenient to introduce dimensionless
fields and coordinates,
\begin{equation}\label{eq:rescaling}
    \Sigma=T\hat\Sigma\,,\qquad
    A_i=T\hat A_i\,,\qquad
    \mathbf{r}=\ell_T\boldsymbol{\eta}\,,
    \qquad
    \ell_T\equiv\frac{\sqrt t}{4\pi T}\,.
\end{equation}
In these variables, the static free-energy functional,
measured relative to the homogeneous vacuum, takes the form
\begin{equation}\label{eq:Ehat}
    E=\frac{T\sqrt t}{4\pi}\,\hat E\,,\qquad
    \hat E=\int d^3\eta\left[
    \frac12\Tr\hat F_{ij}\hat F_{ij}
    +\Tr(\hat D_i\hat\Sigma)^2
    +\hat V(\hat\Sigma)-\hat V_{\rm vac}\right]\,,
\end{equation}
with the rescaled covariant derivative and field strength
\begin{equation}\label{eq:DFhat}
    \hat D_i\hat\Sigma=\partial_i\hat\Sigma-i\hat g_1[\hat A_i,\hat\Sigma]\,,
    \qquad
    \hat F_{ij}=\partial_i\hat A_j-\partial_j\hat A_i
    -i\hat g_1[\hat A_i,\hat A_j]\,,
    \qquad
    \hat g_1\equiv\sqrt{\hat\alpha_1}=\frac{\sqrt t}{4\pi}\,g_1=\sqrt{\frac{\tilde\alpha_1}{N_1}}\,,
\end{equation}
where $\partial_i=\partial/\partial\eta_i$, and the rescaled
potential
\begin{equation}\label{eq:Vhatadj}
    \hat V(\hat\Sigma)=
    \frac{\bar m_\Sigma^2}{24}\Tr\hat\Sigma^2
    +\hat a(\Tr\hat\Sigma^2)^2
    +\hat b\Tr\hat\Sigma^4\,,
\end{equation}
with $\hat a=\tilde a/N_1^2$ and $\hat b=\tilde b/N_1$. The
constant $\hat V_{\rm vac}$ is the value of $\hat V$ at the
vacuum $\hat\Sigma=\langle\Sigma\rangle/T$ of
Eq.~(\ref{eq:vevmain}), so that $\hat E$ vanishes for the
homogeneous vacuum.
Along the fixed flow, the rescaled energy functional and
the corresponding equations of motion are independent of
temperature. The physical masses and tensions are obtained
from the dimensionless solutions through
\begin{equation}\label{eq:defphysical}
    M_{\rm mon}=\frac{T\sqrt t}{4\pi}\hat E_{\rm mon}\,,
    \qquad
    \mu_{\rm str}=T^2\hat E_{\rm str}\,,
    \qquad
    \sigma_{\rm wall}=\frac{4\pi T^3}{\sqrt t}
    \hat E_{\rm wall}\,,
\end{equation}
where $\hat E_{\rm mon}$, $\hat E_{\rm str}$ and
$\hat E_{\rm wall}$ denote the integrals of the rescaled
energy density over three, two and one spatial dimensions,
respectively.

\subsection{Properties of monopoles}\label{sec:monopoles}
To construct a monopole of unit charge, we choose the indices
$k$ and $k+1$, one from each eigenspace of the condensate in
Eq.~(\ref{eq:vevmain}). The rescaled condensate and the
generators of the $SU(2)$ acting on this pair are
\begin{equation}\label{eq:su2embed}
    \setlength{\arraycolsep}{3.5pt}
    \langle\hat\Sigma\rangle=\frac{\langle\Sigma\rangle}{T}
    =\frac1T\begin{pmatrix}
        \lambda_1\,\mathbf 1_{k-1} & & \\
        & \begin{matrix} \lambda_1 & 0\\ 0 & \lambda_2\end{matrix} & \\
        & & \lambda_2\,\mathbf 1_{N_1-k-1}
    \end{pmatrix},
    \qquad
    J^a=\begin{pmatrix}
        \mathbf 0_{k-1} & & \\
        & \tfrac12\tau^a & \\
        & & \mathbf 0_{N_1-k-1}
    \end{pmatrix},
\end{equation}
where $\lambda_1$ and $\lambda_2$ are the two eigenvalues of
$\langle\Sigma\rangle$ in Eq.~(\ref{eq:vevmain}), both proportional
to $T$, and $\tau^a$, $a=1,2,3$, are the Pauli matrices.
For a field that varies in space, the block of $\hat\Sigma$ on
which this $SU(2)$ acts is
\begin{equation}\label{eq:block}
    \hat\Sigma\big|_{k,k+1}
    =d(\mathbf r)\,\mathbf 1_2
    +\tfrac12\,\vec\phi(\mathbf r)\cdot\vec\tau\,,
\end{equation}
where $d$ is invariant under the embedded $SU(2)$ and
$\vec\phi$ is a triplet. The uniform condensate of
Eq.~(\ref{eq:su2embed}) corresponds to
\begin{equation}\label{eq:Deltadef}
    d=\frac{\lambda_1+\lambda_2}{2T}\,,\qquad
    \vec\phi=(0,0,\Delta)\,,\qquad
    \Delta\equiv\frac{\lambda_1-\lambda_2}{T}>0\,.
\end{equation}
The direction of $\vec\phi$ in Eq.~(\ref{eq:Deltadef}) is a
choice. Every $\vec\phi=\Delta\,\hat n$, with $\hat n$ a unit
vector, has the same eigenvalues and is an equivalent vacuum.
It breaks the embedded $SU(2)$ to the $U(1)$ generated by
$\hat n\cdot\vec J$, and the gauge bosons associated with the
two remaining generators acquire mass $M_V=g_1\Delta T$.

Finite energy requires the field to approach a vacuum at large
distance, but not the same vacuum in every direction. For the
't~Hooft--Polyakov monopole
\cite{tHooft:1974kcl,Polyakov:1974ek} the triplet points
radially at large distance $r=|\mathbf r|$ from its centre,
\begin{equation}\label{eq:hedgehog}
    \lim_{r\to\infty}\frac{\vec\phi}{\Delta}
    =\hat r\,,\qquad
    \hat r\equiv\frac{\mathbf r}{r}
    =(\sin\theta\cos\varphi,\,\sin\theta\sin\varphi,\,\cos\theta)\,,
\end{equation}
so that the directions of space cover the sphere of vacuum
orientations once. This configuration cannot be deformed
continuously into the uniform vacuum, and continuity requires
$\vec\phi=0$ at the centre.

Classically, at large distance the only long-range field is that of the
unbroken generator $\hat r\cdot\vec J$. It is a radial magnetic
field of magnitude $1/(g_1r^2)$, and its flux through the
sphere at infinity is the magnetic charge
\begin{equation}\label{eq:gm}
    g_m=\frac{4\pi}{g_1}\,.
\end{equation}
Since the fundamental representation of $SU(N_1)$ carries
$J^3=\pm\tfrac12$, this is the smallest magnetic charge allowed
by the Dirac quantisation condition, $(g_1/2)\,g_m=2\pi$.
The monopole has winding number one, the smallest non-trivial
element of $\pi_1(H_1)=\mathbb Z$ (Sec.~\ref{sec:classif}): the
direction of the triplet covers the sphere of vacuum
orientations once.

In a gauge in which the triplet is aligned with the third direction,
the magnetic field of the monopole is proportional to $J^3$. This
generator is not proportional to the generator $Q$ of
Eq.~(\ref{eq:U1}),
\begin{equation}\label{eq:J3split}
    J^3=\frac{Q}{2k(N_1-k)}+R\,,
    \qquad
    R=\mathrm{diag}\Big(-\tfrac{1}{2k}\,\mathbf 1_{k-1},\,
    \tfrac{k-1}{2k},\,-\tfrac{N_1-k-1}{2(N_1-k)},\,
    \tfrac{1}{2(N_1-k)}\,\mathbf 1_{N_1-k-1}\Big)\,.
\end{equation}
The matrix $R$ is traceless in each block and is therefore a
generator of $SU(k)\times SU(N_1-k)$. The monopole thus
carries magnetic flux of the non-Abelian factors of $H_1$ as
well as of the $U(1)$ generated by $Q$, as the minimal monopole
of $SU(5)$ grand unification carries colour-magnetic
charge~\cite{Dokos:1979vu}.
At high temperature the unbroken non-Abelian factors form a plasma
that screens static magnetic fields beyond the distance
$1/(g_1^2T)\sim t/T$~\cite{Linde:1980ts,Gross:1980br}, so only the
$U(1)$ part of the flux is long-range. The core, of radius
$\sqrt t/T$, is smaller than this distance by a factor $\sqrt t$, and
the profiles and the mass computed below are not affected at leading
order.
A magnetic field of the $U(1)$ generated by $Q$ alone requires
several monopoles. The matrix $2J^3$ has the entry $+1$ on one
index of the first block and $-1$ on one index of the second.
The sum of $n$ such matrices, for monopoles built on different
pairs of indices, is a multiple of $Q$ only if all $k$ indices
of the first block are used equally often, and likewise all
$N_1-k$ indices of the second. Then $n$ is a multiple of both
$k$ and $N_1-k$, and the smallest such number is
$\mathrm{lcm}(k,N_1-k)$: $20$ for $SU(9)$, with one monopole on
each pair of indices, and $5$ for $SU(10)$.

We now turn to the profile of the monopole. In the variables
of Eq.~(\ref{eq:rescaling}) the fields depend on the distance
from the centre only through the dimensionless radius
$\eta=r/\ell_T$. The triplet keeps the radial
direction of Eq.~(\ref{eq:hedgehog}) at all distances, with an
amplitude that depends on $\eta$, $\vec\phi=h(\eta)\,\hat r$.
The spherically symmetric ansatz is
\begin{equation}\label{eq:monansatz}
\begin{aligned}
    \hat\Sigma&=\mathrm{diag}\!\left(
    \hat\lambda_1\,\mathbf 1_{k-1},\,
    d\,\mathbf 1_2+\tfrac12 h\,\hat r\cdot\vec\tau,\,
    \hat\lambda_2\,\mathbf 1_{N_1-k-1}\right),\\
    \hat A_i&=\epsilon_{aij}\hat r_j J^a\,
    \frac{1-K}{\sqrt{\hat\alpha_1}\,\eta}\,,
    \qquad 2d=-(k-1)\hat\lambda_1-(N_1-k-1)\hat\lambda_2\,,
\end{aligned}
\end{equation}
where $\epsilon_{aij}$ is the Levi-Civita symbol. The four
independent profiles, all functions of $\eta$,
are the triplet amplitude $h$, the gauge profile $K$ and the
spectator eigenvalues $\hat\lambda_1$ and $\hat\lambda_2$. Tracelessness fixes $d$, and the eigenvalues of the
central block are $d\pm h/2$.

The usual 't~Hooft--Polyakov monopole has only the two
profiles $h$ and $K$. In both models the remaining $N_1-2$
diagonal entries of $\hat\Sigma$ are singlets under the embedded
$SU(2)$. Although they do not couple directly to its gauge
field, they couple to the triplet through the scalar potential.
As $h$ decreases towards the monopole centre, the spectator
eigenvalues can therefore readjust. This is described by the
two additional profiles $\hat\lambda_1$ and $\hat\lambda_2$, one for each spectator
block.

Substituting the ansatz of Eq.~(\ref{eq:monansatz}) into the
equations of motion derived from Eq.~(\ref{eq:Ehat}), we obtain
\begin{equation}\label{eq:monradial}
\begin{aligned}
    h''+\frac{2}{\eta}h'
    &=\frac{2K^2h}{\eta^2}
    +\left(\frac{\bar m_\Sigma^2}{24}+2\hat a\,\Tr\hat\Sigma^2
    +6\hat b\,d^2+\frac{\hat b}{2}h^2\right)h\,,\\[3pt]
    K''&=\frac{K(K^2-1)}{\eta^2}+\hat\alpha_1 h^2 K\,,\\[3pt]
    \hat\lambda_{1,2}''+\frac{2}{\eta}\hat\lambda_{1,2}'
    &=\left(\frac{\bar m_\Sigma^2}{24}
    +2\hat a\,\Tr\hat\Sigma^2\right)\hat\lambda_{1,2}
    +2\hat b\left(\hat\lambda_{1,2}^3-\frac{\Tr\hat\Sigma^3}{N_1}\right).
\end{aligned}
\end{equation}
Here primes denote derivatives with respect to $\eta$, and the
traces are functions of the profiles,
\begin{equation}\label{eq:montraces}
\begin{aligned}
    \Tr\hat\Sigma^2&=(k-1)\,\hat\lambda_1^2+(N_1-k-1)\,\hat\lambda_2^2
    +2d^2+\tfrac12h^2\,,\\
    \Tr\hat\Sigma^3&=(k-1)\,\hat\lambda_1^3+(N_1-k-1)\,\hat\lambda_2^3
    +2d^3+\tfrac32\,d\,h^2\,,
\end{aligned}
\end{equation}
with $d$ given in Eq.~(\ref{eq:monansatz}). The term proportional
to $\Tr\hat\Sigma^3/N_1$ follows from the tracelessness constraint
on $\hat\Sigma$.
Regularity at the origin and finite energy require
\begin{equation}
\begin{aligned}
    h(0)&=0\,, & K(0)&=1\,, & \hat\lambda_1'(0)&=\hat\lambda_2'(0)=0\,,\\
    h(\infty)&=\Delta\,, & K(\infty)&=0\,, &
    (\hat\lambda_1,\hat\lambda_2)(\infty)&=(\lambda_1,\lambda_2)/T\,.
\end{aligned}
\end{equation}
At the monopole centre, the two eigenvalues $d\pm h/2$
coincide, restoring the embedded $SU(2)$, while the spectator
eigenvalues remain non-zero.
We express the monopole mass in units of the Bogomolny bound
\cite{Bogomolny:1975de,Prasad:1975kr},
\[
    M_{\rm mon}=f\,\frac{4\pi\,\Delta T}{g_1}
    =f\,\frac{\Delta}{\sqrt{\hat\alpha_1}}\;T\sqrt t\,,
    \qquad f\geq1\,,
\]
where $g_1=4\pi\sqrt{\hat\alpha_1/t}$ and $f=1$ in the
Bogomolny--Prasad--Sommerfield limit. The mass is $T\sqrt t$ times
the dimensionless coefficient $f\Delta/\sqrt{\hat\alpha_1}$.
The inverse vector boson mass $M_V^{-1}=(g_1\Delta T)^{-1}$
sets the characteristic size of the gauge core. For definiteness,
we define the core radius $R_{\rm mon}$ as the distance from the
centre at which the gauge profile falls to half its central
value.
In units of $\Delta T$ for the fields and $M_V^{-1}$ for
distances, the profile equations depend only on $N_1$,
$\hat a/\hat\alpha_1$ and $\hat b/\hat\alpha_1$. These quantities
are constant along the fixed flow. Solving Eq.~(\ref{eq:monradial})
for the four benchmarks below, we find
$f\simeq1.18$\footnote{The four values, $f=1.178$ ($SU(9)$, Model~A), $1.175$
($SU(9)$, Model~B), $1.179$ ($SU(10)$, Model~A) and $1.179$
($SU(10)$, Model~B), differ only in the third
decimal place.} and
$M_V R_{\rm mon}\simeq1.67$. Hence
\begin{equation}\label{eq:fdef}
    M_{\rm mon}\simeq1.18\,\frac{\Delta}{\sqrt{\hat\alpha_1}}\,T\sqrt t\,,
    \qquad
    R_{\rm mon}\simeq\frac{1.67}{4\pi\sqrt{\hat\alpha_1}\,\Delta}\,
    \frac{\sqrt t}{T}\,.
\end{equation}

\noindent\begin{minipage}{\linewidth}
At fixed $N_1$, the two benchmarks have the same gauge group and
matter content in the ordered sector. Model~A has several complex fundamental
scalars in the heat sink, whereas Model~B has a single real
adjoint scalar. The heat sink remains symmetric
but contributes to the thermal mass of $\Sigma$ through the
portal coupling. It thus affects $\Delta$ and hence the monopole
mass and radius.
\begin{center}
\setlength{\tabcolsep}{4pt}
\begin{tabular}{@{}lclcccc@{}}
\toprule
Benchmark & Model & Heat-sink scalars & $\hat\alpha_1$ & $\Delta$ & $M_{\rm mon}/(T\sqrt t)$ & $R_{\rm mon}T/\sqrt t$\\
\midrule
$SU(9)$ & A & 43 fundamentals of $SU(57)$ & 3 & 0.379 & 0.258 & 0.203\\
$SU(9)$ & B & 1 adjoint of $SU(74)$ & 3 & 0.402 & 0.273 & 0.192\\
$SU(10)$ & A & 46 fundamentals of $SU(56)$ & 1.5 & 0.170 & 0.164 & 0.638\\
$SU(10)$ & B & 1 adjoint of $SU(89)$ & 1.5 & 0.468 & 0.451 & 0.231\\
\bottomrule
\end{tabular}
\captionof{table}{Monopole masses and core radii for the four
fixed-flow benchmarks.}\label{tab:monprops}
\end{center}
\end{minipage}

\begin{figure}[tbp]
\centering
\includegraphics[width=\textwidth]{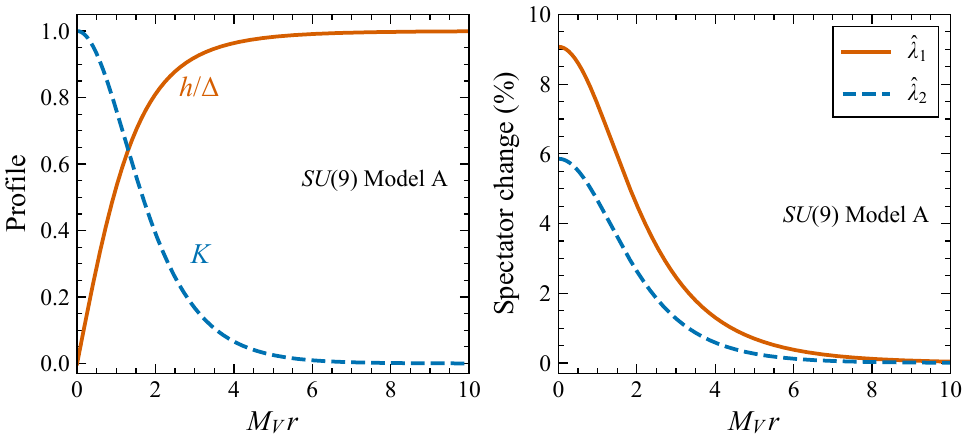}
\caption{Monopole profiles for $SU(9)$ in Model~A as functions of
radius $r$, measured in units of the inverse vector boson mass $M_V^{-1}$.
The left panel shows the normalised triplet amplitude $h/\Delta$ and
gauge profile $K$.
The right panel shows the percentage change in each spectator magnitude
relative to its vacuum value far from the monopole.}
\label{fig:mon}
\end{figure}
\smallskip
\noindent At fixed $T$ and $t$, $SU(10)$ in Model~B gives the heaviest monopole (Table~\ref{tab:monprops}).
Its eigenvalue splitting $\Delta$ is the largest of the four,
and its smaller $\hat\alpha_1$ relative to the $SU(9)$ benchmarks
enhances the mass by a further factor of $\sqrt{2}$ through
$M_{\rm mon}\propto\Delta/\sqrt{\hat\alpha_1}$.
The two $SU(10)$ benchmarks have the same gauge coupling. In Model~A the negative portal
contribution almost cancels the positive gauge and scalar
contributions to the thermal mass, leaving $\bar m_\Sigma^2=-1.32$.
In Model~B the stronger portal contribution gives $\bar m_\Sigma^2=-11.28$.
With similar quartic couplings, this leads to a larger splitting
($0.468$ versus $0.170$), making the Model~B monopole $2.75$ times as
heavy and reducing its core radius by the same factor.

\FloatBarrier
The left panel of Fig.~\ref{fig:mon} shows the profile functions of
the scalar and gauge fields, $h/\Delta$ and $K$, as functions of the
radial distance for $SU(9)$ in Model~A. The right panel shows
the percentage change of the spectator fields $\hat\lambda_1$ and $\hat\lambda_2$
relative to their vacuum values, for the same benchmark.
There $|\hat\lambda_1|$ and $|\hat\lambda_2|$
increase by $9\%$ and $6\%$ at the centre. Allowing this
readjustment broadens the core and lowers the monopole mass
by $3.5\%$ relative to the solution with the spectators fixed at
their vacuum values. For $SU(10)$ the spectator blocks have equal
size and the two magnitudes increase by the same fraction,
$6.8\%$ in Model~B and $6.5\%$ in Model~A.
In Model~A this readjustment lowers the mass by $3.0\%$.

\subsection{Properties of domain walls}\label{sec:walls}
In the two $SU(9)$ benchmarks, the global $\mathbb Z_2$
exchanges two vacua distinguished by the sign of $\Tr\Sigma^3$.
One has five positive and four negative eigenvalues. The other has
four positive and five negative. In the $SU(10)$ benchmarks
the two spectra coincide up to a permutation, so the sign
symmetry remains unbroken.

Consider a planar wall normal to the $z$-axis. With
$\eta=z/\ell_T$ and $\hat\Sigma_\pm=\hat\Sigma(\pm\infty)$,
the boundary conditions are
\begin{equation}\label{eq:wallvac}
    \hat\Sigma_-=\frac{\Delta}{9}\,\mathrm{diag}(4\,\mathbf 1_5,-5\,\mathbf 1_4),\qquad
    \hat\Sigma_+=-U\hat\Sigma_-U^\dagger,\quad U\in SU(9).
\end{equation}
We look for a wall without gauge field, $\hat A_i=0$. This is
consistent only if the wall itself does not act as a source for
the gauge field. A source appears in the energy of
Eq.~(\ref{eq:Ehat}) as a term linear in $\hat A_i$: if such a
term is present, $\hat A_i=0$ does not solve the field equation of
the gauge field. The components of $\hat A_i$ along the wall
enter the energy quadratically, because $\hat\Sigma$ does not vary
in those directions, and are not sourced. For the
component $\hat A_z$, expanding the gradient term with
$\hat D_z\hat\Sigma=\hat\Sigma'-i\hat g_1[\hat A_z,\hat\Sigma]$
gives
\begin{equation}\label{eq:walllinear}
    \Tr(\hat D_z\hat\Sigma)^2=\Tr\hat\Sigma'^2
    -2i\hat g_1\Tr\big(\hat A_z\,[\hat\Sigma,\hat\Sigma']\big)
    +\mathcal O(\hat A_z^2)\,,
\end{equation}
where a prime denotes $d/d\eta$ and we used
$\Tr(\hat\Sigma'[\hat A_z,\hat\Sigma])=\Tr(\hat A_z[\hat\Sigma,\hat\Sigma'])$.
The linear term is the coupling of $\hat A_z$ to the current
$-i[\hat\Sigma,\hat\Sigma']$ carried by the scalar field. The wall
does not source the gauge field only if this current vanishes,
$[\hat\Sigma,\hat\Sigma']=0$. At one point of the wall we choose
the basis in which $\hat\Sigma$ is diagonal. Since $\hat\Sigma'$
commutes with it, $\hat\Sigma'$ can be taken diagonal in the same
basis. The scalar equation gives $\hat\Sigma''$ as a polynomial in
$\hat\Sigma$, which is diagonal whenever $\hat\Sigma$ is. A field
that is diagonal with a diagonal derivative at one point therefore
remains diagonal across the whole wall, and only its eigenvalues
vary.

The two vacua are related by a sign reversal up to a permutation
of the eigenvalues. In units of $\Delta/9$, two possible assignments are
\begin{equation}\label{eq:wallbc}
\begin{array}{l@{\qquad}rrrr@{\quad}r@{\quad}rrrr}
\text{Left vacuum}           &+4&+4&+4&+4&+\mathbf{4}&-5&-5&-5&-5\\
\text{Right, straight kink}  &-4&-4&-4&-4&-\mathbf{4}&+5&+5&+5&+5\\
\text{Right, permuted}       &+5&+5&+5&+5&-\mathbf{4}&-4&-4&-4&-4
\end{array}
\end{equation}
The last two rows contain the same eigenvalues in a different
order. They are related by a gauge rotation and represent the same
physical vacuum, with $\Tr\hat\Sigma^3$ of sign opposite to that of
the left vacuum. All nine
entries change sign for the straight kink, whereas only the fifth
changes sign for the permutation shown. There are five inequivalent
assignments, with $1,3,5,7$ or $9$ sign changes~\cite{Pogosian:2001fm}.
The number of sign changes thus labels the solution, not the
vacuum on the right.

Writing $\hat\Sigma=\mathrm{diag}(\hat\lambda_1,\ldots,\hat\lambda_9)$,
the excess free energy per unit area is
\begin{equation}\label{eq:walltension}
    \sigma_{\rm wall}=\frac{4\pi T^3}{\sqrt t}\,\hat E_{\rm wall},
    \qquad
    \hat E_{\rm wall}=\int_{-\infty}^{\infty}d\eta\,
    \left[\sum_{i=1}^9(\hat\lambda_i')^2+\hat V(\hat\Sigma)-\hat V_{\rm vac}\right].
\end{equation}
Varying the profiles subject to $\sum_i\hat\lambda_i=0$ gives
\begin{equation}\label{eq:wallradial}
    \hat\lambda_i''=
    \left(\frac{\bar m_\Sigma^2}{24}
    +2\hat a\,\Tr\hat\Sigma^2\right)\hat\lambda_i
    +2\hat b\left(\hat\lambda_i^3-\frac{\Tr\hat\Sigma^3}{9}\right),
    \qquad i=1,\ldots,9\,.
\end{equation}
The trace subtraction enforces $\sum_i\hat\lambda_i''=0$.

For $\hat\Sigma_+=-\hat\Sigma_-$, the assignment in which all nine
eigenvalues change sign, a straight path
$\hat\Sigma=f(\eta)\hat\Sigma_-$ reduces Eq.~(\ref{eq:wallradial})
to $f''=(\bar m_\Sigma^2/24)f(1-f^2)$, the equation of the kink of
a single real scalar field with a double-well potential. Its
solution is
\begin{equation}\label{eq:wallkink}
    \hat\Sigma(\eta)=-\hat\Sigma_-\tanh(\eta/\xi),\qquad
    \xi=\sqrt{\frac{48}{-\bar m_\Sigma^2}},\qquad
    \hat E_{\rm kink}=\frac{8}{3\xi}\Tr\hat\Sigma_-^2\,.
\end{equation}
All nine eigenvalues vanish at its centre, restoring $SU(9)$.
We find below that it has the highest tension of the solutions we consider.

We have solved Eq.~(\ref{eq:wallradial}) numerically for all five
assignments, with the eigenvalues that change sign vanishing at the
same $z$. For five and seven sign changes we find more than
one such solution and keep the one of lowest tension. In both
benchmarks the tension increases with the number of sign changes
(Table~\ref{tab:wallprops}). This is intuitively clear: an eigenvalue
that changes sign must pass through zero, far from its vacuum
value, and each such eigenvalue adds to the energy of the wall.
We show the wall of lowest tension, in which only one eigenvalue
changes sign. It connects
the first and last rows of Eq.~(\ref{eq:wallbc}). Its profile is
\begin{equation}\label{eq:wallansatz}
    \hat\Sigma(\eta)=\mathrm{diag}\bigl(\hat\lambda_+\,\mathbf 1_4,
    \hat\lambda_0,\hat\lambda_-\,\mathbf 1_4\bigr),\qquad
    4\hat\lambda_++\hat\lambda_0+4\hat\lambda_-=0\,.
\end{equation}
At the centre $\hat\lambda_0=0$ and $\hat\lambda_+=-\hat\lambda_-\ne0$,
leaving $S(U(4)\times U(1)\times U(4))$ unbroken. A wall of this
kind was found for $SU(5)$ in Ref.~\cite{Pogosian:2000xv}.
The cubic invariant $\Tr\hat\Sigma^3$ changes sign while
$\Tr\hat\Sigma^2$ retains $98.8\%$ (Model~A) or $98.6\%$ (Model~B) of
its vacuum value at the centre. The wall thus avoids the
energy cost of suppressing the entire condensate.

\begin{figure}[tbp]
\centering
\includegraphics[width=\textwidth]{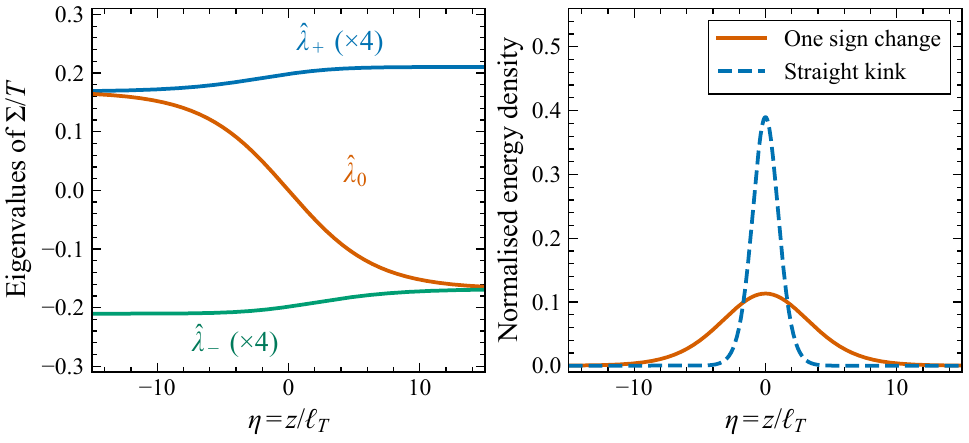}
\caption{Wall profiles in $SU(9)$ Model~A versus $\eta=z/\ell_T$. The left panel shows the nine eigenvalues of $\Sigma/T$ on the lowest-tension wall. Only
$\hat\lambda_0$ changes sign. The right panel compares the energy densities of this wall (solid)
and the straight kink (dashed), each normalised to unit area.}
\label{fig:wall}
\end{figure}
To compare the two profiles in Fig.~\ref{fig:wall}, we define
the thickness $\delta_{\rm wall}$ as the distance between the
points enclosing the central $76\%$ of the tension, with $12\%$
in each tail. For the straight kink this gives
$\delta_{\rm kink}\simeq1.288\,\xi\ell_T$.
\begin{center}
\begin{minipage}{\linewidth}
\centering
\begin{tabular}{@{}ccccc@{}}
\toprule
 & \multicolumn{2}{c}{$SU(9)$ Model~A} & \multicolumn{2}{c}{$SU(9)$ Model~B}\\
\cmidrule(lr){2-3}\cmidrule(l){4-5}
Sign changes & $\sigma_{\rm wall}\sqrt t/T^3$ &
$\delta_{\rm wall}T/\sqrt t$ &
$\sigma_{\rm wall}\sqrt t/T^3$ &
$\delta_{\rm wall}T/\sqrt t$\\
\midrule
1 & 0.164 & 0.682 & 0.194 & 0.648\\
3 & 0.713 & 0.524 & 0.839 & 0.498\\
5 & 1.48 & 0.442 & 1.73 & 0.422\\
7 & 2.73 & 0.345 & 3.13 & 0.333\\
9 & 5.55 & 0.197 & 6.06 & 0.203\\
\bottomrule
\end{tabular}
\captionof{table}{Fixed-flow tension and thickness of the solutions in
which the eigenvalues that change sign vanish at the same $z$. The
solution with nine sign changes is the straight kink.}\label{tab:wallprops}
\end{minipage}
\end{center}
The wall with one sign change has about one thirtieth of the
kink tension and is over three times as thick (Table~\ref{tab:wallprops}).
Along the fixed flow its tension grows as $T^3/\sqrt t$ and
its thickness falls as $\sqrt t/T$.

Only the first row of Table~\ref{tab:wallprops} is a single wall.
A solution with $n>1$ sign changes is $n$ walls with one sign change
placed at the same $z$. It connects the same two vacua and carries
the same $\mathbb Z_2$ charge as one wall, and no conserved quantity
distinguishes it from one. Its tension exceeds $n$ times that of a
single wall, so the walls repel, as found for kinks and antikinks of
$SU(N)\times\mathbb Z_2$ in
Refs.~\cite{Pogosian:2001pq,Pogosian:2002ua}: minimising the energy with the nine
eigenvalues independent, they move apart along $z$ and the tension
approaches $n$ times that of a single wall.
Expanding the static free energy to quadratic order about each
solution, we find that the four solutions with $n>1$ are also unstable
to off-diagonal perturbations of the adjoint field: they are
saddle points of the energy, and relaxing them numerically with all
components of the field leaves, in all the cases we tried, a single
wall with one sign change. For this wall we find no negative mode
among the scalar perturbations in either benchmark. It is the only
stable wall we find. The same pattern was found for $SU(5)$, where
the straight kink is unstable and a lighter wall is stable to small
perturbations in part of the parameter
space~\cite{Pogosian:2000xv,Pogosian:2001fm}. For odd $N_1$ these
walls coexist with the monopoles of Sec.~\ref{sec:monopoles}. The
interaction of monopoles with domain walls was studied for
$SU(5)\times\mathbb Z_2$ in
Refs.~\cite{Dvali:1997sa,Pogosian:1999zi}.

\FloatBarrier

\subsection{Properties of strings}
\label{sec:strings}

The breaking of $SU(N_1)$ alone produces no strings, since
$\pi_1(G_1/H_1)=0$. Strings appear for even $N_1$, when a
$\mathbb Z_2$ symmetry that reverses the sign of $\Sigma$ is
gauged. For even $N_1$ such a symmetry is unbroken, because a
gauge transformation undoes the change of sign of the condensate
(Sec.~\ref{sec:breaking}). The models have two such symmetries
(Sec.~\ref{sec:modelA}): the internal $\mathbb Z_2$,
$\Sigma\to-\Sigma$, and charge conjugation, $\Sigma\to-\Sigma^T$.
We take the gauged $\mathbb Z_2$ to be an exact discrete gauge
symmetry of the model, with no further dynamics associated with
it~\cite{Krauss:1988zc}.
We first gauge the internal $\mathbb Z_2$, which gives an Alice
string \cite{Schwarz:1982ec,Alford:1990mk,Bucher:1991qhl}, and
return to charge conjugation at the end of the section.

For even $N_1$ the condensate is
$\langle\hat\Sigma\rangle=(\lambda_1/T)\,\mathrm{diag}(\mathbf 1_k,-\mathbf 1_k)$
with $k=N_1/2$. The change of sign followed by the block exchange
$w$ of Eq.~(\ref{eq:wswap}) leaves it invariant,
\begin{equation}\label{eq:Z2stab}
    -\,w\,\langle\hat\Sigma\rangle\,w^\dagger
    =\langle\hat\Sigma\rangle\,.
\end{equation}
If the $\mathbb Z_2$ is global, there are no strings. When it is
gauged, the gauge group is $SU(N_1)\times\mathbb Z_2$. Its
elements are the pairs $(U,z)$ of a matrix $U\in SU(N_1)$ and a
sign $z=\pm1$, with the product $(U,z)(U',z')=(UU',zz')$. They act
on the scalar field as
\begin{equation}\label{eq:GZ2}
    (U,z):\quad\Sigma\to z\,U\Sigma U^\dagger\,.
\end{equation}
The unbroken gauge group consists of the elements that
leave $\langle\hat\Sigma\rangle$ invariant. There are two types,
one with $z=+1$ and one with $z=-1$,
\begin{equation}\label{eq:H1even}
\begin{aligned}
    \Sigma&\to
    \begin{pmatrix}U_1&0\\0&U_2\end{pmatrix}\Sigma
    \begin{pmatrix}U_1&0\\0&U_2\end{pmatrix}^{\!\dagger},\\[4pt]
    \Sigma&\to-
    \begin{pmatrix}0&U_2\\-U_1&0\end{pmatrix}\Sigma
    \begin{pmatrix}0&U_2\\-U_1&0\end{pmatrix}^{\!\dagger},
\end{aligned}
\end{equation}
with $U_1,U_2\in U(k)$ and $\det U_1\det U_2=1$. Those of the first
type rotate each block of the condensate into itself and form
$H_1=S(U(k)\times U(k))$, the unbroken group of the theory without
the gauged $\mathbb Z_2$. Those of the second type are the products
of $(w,-1)$, the transformation of Eq.~(\ref{eq:Z2stab}), with the
elements of $H_1$. The unbroken gauge group is thus enlarged from
$H_1$ to two disconnected parts, the transformations of the first
and of the second type, and is twice as large. For even $k$ the exchange of the two blocks
has unit determinant and squares to the identity, and the group is
the semidirect product $S(U(k)\times U(k))\rtimes\mathbb Z_2$. For
odd $k$ the block-exchanging elements of $SU(N_1)$, such as $w$,
square to $-\mathbf 1$ instead. Since $-\mathbf 1$ leaves $\Sigma$
unchanged, the group acts on $\Sigma$ as the same semidirect product,
while two exchanges change the sign of the fields in the fundamental
representation.

We now describe the string. Let $r$ be the distance from its
axis and $\theta$ the angle around it. At large $r$ the scalar
field can be taken as
\begin{equation}\label{eq:stringvev}
    \hat\Sigma(\theta)=\frac{\lambda_1}{T}
    \begin{pmatrix}
        \cos\tfrac{\theta}{2}\,\mathbf 1_k
        & \sin\tfrac{\theta}{2}\,\mathbf 1_k\\[3pt]
        \sin\tfrac{\theta}{2}\,\mathbf 1_k
        & -\cos\tfrac{\theta}{2}\,\mathbf 1_k
    \end{pmatrix}.
\end{equation}
For every $\theta$ this is a gauge rotation of
$\langle\hat\Sigma\rangle$, and the accompanying gauge field
makes the covariant derivative vanish. After one turn
$\hat\Sigma(2\pi)=-\hat\Sigma(0)$: the field returns to its
value only up to a transformation in the second line of
Eq.~(\ref{eq:H1even}).

The string is thus the flux line of a discrete gauge symmetry
\cite{Krauss:1988zc,Alford:1988sj,Preskill:1990bm}. It is
topological and carries a $\mathbb Z_2$ charge: the
transformation of the fields around it belongs to the second line
of Eq.~(\ref{eq:H1even}), which cannot be deformed continuously
to the first. The charge is conserved modulo two, and the
interactions of the strings reflect this. Around the string the
two $U(k)$ blocks of $H_1$ are exchanged, and the generator
$Q\propto\mathrm{diag}(\mathbf 1_k,-\mathbf 1_k)$ of the unbroken
$U(1)$ returns as $wQw^\dagger=-Q$. Any particle charged under
this $U(1)$ therefore returns with the opposite charge when
carried around the string, and a monopole returns as an
antimonopole. This is the defining property of an Alice string.

We now turn to the profile of the string. We keep the
angular dependence of Eq.~(\ref{eq:stringvev}) at all distances
and, as for the monopole, denote by $h$ and $K$ the profiles of the
scalar and gauge fields, now functions of $\eta=r/\ell_T$. Since
$\lambda_2=-\lambda_1$ for even $N_1$, $\Delta=2\lambda_1/T$, and the ansatz is
\begin{equation}\label{eq:stransatz}
    \hat\Sigma=\frac{h}{2}
    \begin{pmatrix}
        \cos\tfrac{\theta}{2}\,\mathbf 1_k
        & \sin\tfrac{\theta}{2}\,\mathbf 1_k\\[3pt]
        \sin\tfrac{\theta}{2}\,\mathbf 1_k
        & -\cos\tfrac{\theta}{2}\,\mathbf 1_k
    \end{pmatrix},
    \qquad
    \hat A_\theta=-\frac{1-K}{4\sqrt{\hat\alpha_1}\,\eta}
    \begin{pmatrix}
        0 & -i\,\mathbf 1_k\\
        i\,\mathbf 1_k & 0
    \end{pmatrix},
\end{equation}
where $\hat A_\theta$ is the component of the gauge field along
the circle around the axis, the only one that does not vanish.
All $N_1$ eigenvalues of $\hat\Sigma$ are equal to $\pm h/2$, so
the string has no spectators. Inserting the ansatz in
Eq.~(\ref{eq:Ehat}), we obtain the energy per unit length
\begin{equation}\label{eq:strE}
    \hat E_{\rm str}=\frac{\pi N_1}{2}\int_0^\infty\!\eta\,d\eta
    \left[\frac{K'^2}{4\hat\alpha_1\eta^2}+h'^2
    +\frac{K^2h^2}{4\eta^2}
    +\frac{N_1\hat a+\hat b}{4}\,(\Delta^2-h^2)^2\right],
\end{equation}
where $\Delta^2=-\bar m_\Sigma^2/[12(N_1\hat a+\hat b)]$, and the
radial equations
\begin{equation}\label{eq:strradial}
\begin{aligned}
    h''+\frac{1}{\eta}h'&=\frac{K^2h}{4\eta^2}
    -\frac{N_1\hat a+\hat b}{2}\,(\Delta^2-h^2)\,h\,,\\[3pt]
    K''-\frac{1}{\eta}K'&=\hat\alpha_1h^2K\,.
\end{aligned}
\end{equation}
The boundary conditions are
\begin{equation}\label{eq:strbc}
    h(0)=0\,,\qquad K(0)=1\,,\qquad
    h(\infty)=\Delta\,,\qquad K(\infty)=0\,.
\end{equation}
Close to the axis $K\simeq1$, and the potential term in the first of
Eqs.~(\ref{eq:strradial}) is suppressed by $\eta^2$ relative to the
term $K^2h/(4\eta^2)$. The equation reduces to
$h''+h'/\eta=h/(4\eta^2)$, so that $h\propto\sqrt\eta$. An ordinary
vortex, whose field turns once around the axis, has $h\propto\eta$;
the square root reflects the dependence of the condensate on
$\theta/2$ in Eq.~(\ref{eq:stringvev}). On the axis
of the string $\hat\Sigma=0$ and the full $SU(N_1)$ is restored.

Equation~(\ref{eq:strE}) is the energy of a Nielsen--Olesen vortex
\cite{Nielsen:1973cs} with half a unit of flux. The profiles in units of $\Delta$ and
$M_V^{-1}$ depend on a single parameter, the ratio of the mass
$M_S$ of the fluctuations of $h$ to the vector boson mass
$M_V=g_1\Delta T$,
\begin{equation}\label{eq:MSMV}
    \frac{M_S^2}{M_V^2}=\frac{N_1\hat a+\hat b}{\hat\alpha_1}\,,
\end{equation}
which is constant along the fixed flow. In the two $SU(10)$
benchmarks $M_S/M_V=1.60$ and $1.69$. Since $M_S>M_V$,
completing the squares in Eq.~(\ref{eq:strE}) gives the
Bogomolny bound \cite{Bogomolny:1975de}
\begin{equation}\label{eq:strbound}
    \mu_{\rm str}=T^2\hat E_{\rm str}>\pi\,\Tr\langle\Sigma\rangle^2
    =\frac{\pi N_1}{4}\,\Delta^2T^2\,.
\end{equation}
The bound is saturated for $M_S=M_V$, that is when the quartic and
gauge couplings are related by $N_1a+b=\alpha_1$. An Alice string of
this kind was constructed in Ref.~\cite{Chatterjee:2017jsi} in a
model that can be embedded in a supersymmetric theory, where such a
relation is natural. Here the fixed-flow equations do not allow it:
solving them for even $N_1$ we find $M_S/M_V>1.26$. We solve Eq.~(\ref{eq:strradial})
numerically for the two $SU(10)$ benchmarks. The tension lies
$15\%$ (Model~A) and $17\%$ (Model~B) above the bound, and
the radius $R_{\rm str}$ at which $K=1/2$ is
$M_VR_{\rm str}\simeq1.43$ in Model~A and $1.42$ in Model~B. The
results are collected in Table~\ref{tab:strprops}.
\begin{center}
\begin{minipage}{\linewidth}
\centering
\begin{tabular}{@{}lccccc@{}}
\toprule
Benchmark & $\Delta$ & $M_S/M_V$ & $\mu_{\rm str}/T^2$ &
$\mu_{\rm str}/(\pi\Tr\langle\Sigma\rangle^2)$ &
$R_{\rm str}T/\sqrt t$\\
\midrule
$SU(10)$ Model~A & 0.170 & 1.60 & 0.260 & 1.15 & 0.549\\
$SU(10)$ Model~B & 0.468 & 1.69 & 2.01 & 1.17 & 0.198\\
\bottomrule
\end{tabular}
\captionof{table}{Tension and core radius of the Alice string for the
two $SU(10)$ fixed-flow benchmarks.}\label{tab:strprops}
\end{minipage}
\end{center}

\begin{figure}[tbp]
\centering
\includegraphics[width=\textwidth]{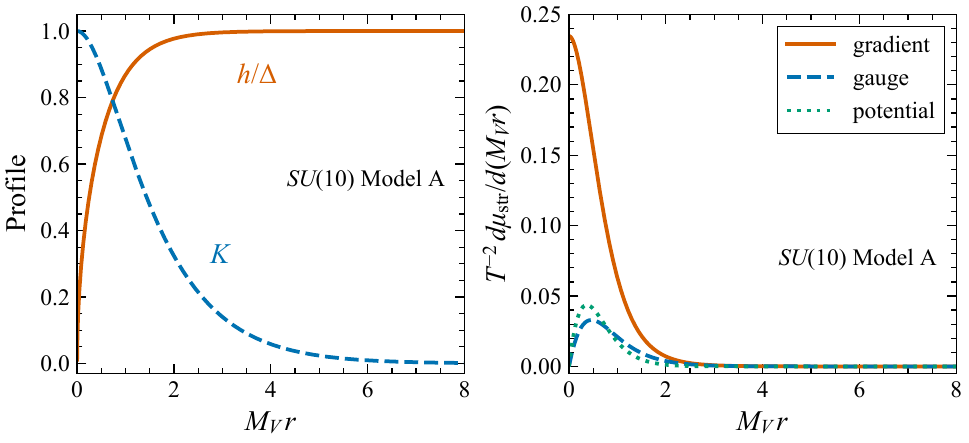}
\caption{Alice string for $SU(10)$ in Model~A as a function of the
distance $r$ from the axis, in units of $M_V^{-1}$. The left panel
shows the scalar profile $h/\Delta$ and the gauge profile $K$. The
right panel shows the contributions to the tension per unit radius
of the scalar gradient, the gauge field and the potential.}
\label{fig:string}
\end{figure}
Figure~\ref{fig:string} shows the solution for $SU(10)$ in Model~A.
The two profiles vary on different scales (left panel). The scalar
field rises as $\sqrt r$ and reaches half of its asymptotic value
already at $M_Vr\simeq0.25$, whereas the gauge profile falls to one
half only at $M_Vr\simeq1.43$. The condensate is thus recovered
close to the axis, while the magnetic flux spreads over a region
about six times wider. The right panel shows where the tension
resides. About $70\%$ of it is the gradient energy of the scalar
field, which is concentrated near the axis: half of the tension lies
within $M_Vr<0.5$. The gauge field and the potential contribute
$15\%$ each. The two are equal because the gauge term decreases and the
potential term increases when the string is made wider, both as the
square of the width, while the gradient term does not change; the
solution is the width at which they balance.

The two models have nearly the same $M_S/M_V$, so their strings
have the same shape and differ through $\Delta$. The tension grows
as $\Delta^2$ and the radius falls as $1/\Delta$: the string of
Model~B has $7.7$ times the tension and about one third of the
radius of that of Model~A.

The solution assumes the symmetric ansatz of
Eq.~(\ref{eq:stransatz}). To test whether a less symmetric
configuration has a lower tension, we discretised all components of
the fields in the plane transverse to the string, perturbed the
solution at random and minimised the energy numerically. The fields
returned to the symmetric string, and we found no configuration of
lower tension.

When charge conjugation is gauged instead
\cite{Kiskis:1978ed,Arias-Tamargo:2019jyh,Heidenreich:2021xpr,Arias-Tamargo:2022nlf}, the same steps apply
with $\Sigma^T$ in place of $\Sigma$ on the right-hand side of the
second line of Eq.~(\ref{eq:H1even}), and the far field of
Eq.~(\ref{eq:stringvev}), a symmetric matrix, can again be used.
The resulting string differs from the Alice string in two
respects. First, charge conjugation acts on the gauge field as
$A_\mu\to-A_\mu^T$, so $Q$ returns as $-wQ^Tw^\dagger=+Q$. A
particle charged under the $U(1)$ therefore returns with the same
charge when carried around the string, and a monopole returns as a
monopole: the reversal of the charge by $w$ is undone by charge
conjugation. The string
acts only on the non-Abelian factors of $H_1$, whose two $SU(k)$
are exchanged and their representations conjugated. Second,
the string has no core in the fields of the model. A gauge rotation
brings the condensate to
$(\lambda_1/T)\big(\begin{smallmatrix}0&-i\mathbf 1_k\\ i\mathbf 1_k&0\end{smallmatrix}\big)$,
an antisymmetric matrix, which is invariant under
$\Sigma\to-\Sigma^T$ without the help of $w$. The scalar field
can therefore keep this constant value everywhere around the string,
with $\hat A_i=0$. Particles carried around the line are still
transformed as described above, but $\Sigma$ and the $SU(N_1)$ gauge
field do not contribute to its tension, and there is no profile to
determine. With an exact $\mathbb Z_2$ the line carries no energy: it
has no core and no tension, and it is not a string in the usual
sense.\footnote{If the $\mathbb Z_2$ is instead the remnant of a
continuous gauge symmetry broken at a scale $M$~\cite{Krauss:1988zc},
the line is the vortex of that breaking, with a core of size $1/M$ and
a tension of order $M^2$, which then adds to the tension of the Alice
string as well. The discrete description requires $M\gg T$, and the
strings persist to arbitrarily high temperature only if $M$ itself
grows with $T$.}

\subsection{Temperature dependence of the defects}\label{sec:defectsT}

The three defects depend on the temperature in a way that has no
counterpart when the symmetry is restored at high temperature. We
collect here what Eq.~(\ref{eq:defscaling}) implies for their
existence, their size and their thermal abundance.

When a symmetry is broken at zero temperature and restored above
$T_c$, the masses and tensions of the defects are set by the
zero-temperature scale of the breaking. They decrease as the
temperature is raised, the cores widen, and above $T_c$ there are no
defects~\cite{Zeldovich:1974uw,Kibble:1976sj}. Here there is no
symmetry-restoring transition in the ultraviolet.
Monopoles, walls and Alice strings exist at arbitrarily high
temperature and become heavier as it increases,
$M_{\rm mon}\propto\sqrt t\,T$, $\mu_{\rm str}\propto T^2$ and
$\sigma_{\rm wall}\propto T^3/\sqrt t$. Their sizes $R_{\rm mon}$,
$R_{\rm str}$ and $\delta_{\rm wall}$ decrease as $\sqrt t/T$, while
they grow as $\sqrt t$ relative to the thermal wavelength $1/T$. In
units of the temperature the dependence is therefore only
logarithmic, and for the string it is absent: $\mu_{\rm str}/T^2$
carries no logarithm, because the tension of a vortex depends on the
couplings only through the ratio $M_S/M_V$, which is constant along
the fixed flow. The core of the Alice string is also the only region
in which the symmetric phase is realised: in the ordered phase
$SU(N_1)$ is broken everywhere away from the string, but it is
unbroken on its axis.

The energies of the defects in units of the temperature also behave
unlike the usual case. Usually the Boltzmann factor
$\exp(-M_{\rm mon}/T)$ of a monopole becomes small only once
the temperature has fallen below its mass. Here the mass grows faster
than the temperature,
$M_{\rm mon}/T=(f\Delta/\sqrt{\hat\alpha_1})\,\sqrt t$, with the
coefficient of $\sqrt t$ given in Table~\ref{tab:monprops}. In the
regime $t\gg t_c$ of Sec.~\ref{sec:bench} the Boltzmann factor is
therefore very small, and it decreases further as the temperature
rises. The same holds for walls and strings, whose
smallest configurations cost an energy of the same form. A closed
wall of radius $\delta_{\rm wall}$ costs
$4\pi\sigma_{\rm wall}\delta_{\rm wall}^2\simeq\sqrt t\,T$ in both
$SU(9)$ benchmarks, and a loop of Alice string of radius
$R_{\rm str}$ costs
$2\pi R_{\rm str}\mu_{\rm str}\simeq0.9\,\sqrt t\,T$ in Model~A and
$2.5\,\sqrt t\,T$ in Model~B for $SU(10)$. Larger walls and loops
cost more, $4\pi R^2\sigma_{\rm wall}$ and $2\pi R\mu_{\rm str}$ for
radius $R$. A complete study of the cosmology of the
defects will appear in Ref.~\cite{Muco:2026cosmo}.

\section{Conclusions}\label{sec:concl}
We have studied infinite heat order with a real adjoint order parameter and determined the topological defects of the ordered phase. A single scalar multiplet cannot order at high temperature through its own interactions. Order requires a second, larger sector, the heat sink, coupled to the first through a negative quartic portal. The heat sink stays symmetric, and its entropy gain outweighs the cost of the condensate.

We realised this mechanism in two completely asymptotically free models. In both, the ordered sector is an $SU(N_1)$ gauge theory with a real adjoint scalar, and the heat sink is a second gauge group with fundamental scalars in Model~A and with an adjoint scalar in Model~B. We studied $SU(9)$ and $SU(10)$, which represent odd and even $N_1$.

The ordered phases discussed here support three kinds of defects. All of them support monopoles. In addition, for odd $N_1$ they support domain walls, and for even $N_1$ strings, when the $\mathbb Z_2$ symmetry of the adjoint scalar is gauged. These are Alice strings: a particle carried around one of them returns with the opposite charge under the unbroken $U(1)$. The radius of a monopole or of a string and the thickness of a wall are set by the same characteristic scale, $\sqrt t/T$, where $T$ is the temperature, $\Lambda$ is the dynamical scale of the $SU(N_1)$ gauge group and $t=\ln(T/\Lambda)$. The monopole mass grows as $\sqrt t\,T$, the string tension as $T^2$ and the wall tension as $T^3/\sqrt t$: the monopole and the wall carry opposite powers of the logarithm, and the string none.

These defects differ in several ways from those of a symmetry that is restored at high temperature. There is no symmetry-restoring transition in the ultraviolet, so they exist at arbitrarily high temperature. As the temperature rises they become heavier and smaller, while they grow relative to the thermal wavelength $1/T$, which justifies their classical description. A rich and non-standard cosmology naturally arises in these models, and its study is currently under way~\cite{Muco:2026cosmo}.

\section*{Acknowledgments}
We thank Borut Bajc for his collaboration in the early stages of this work and for many valuable discussions. The work of G.M. and F.S. is partially supported by the Carlsberg Foundation, Semper Ardens grant CF22-0922. F.S. and J.T. acknowledge support from the Royal Society under grant IES\textbackslash R1\textbackslash 261011. We acknowledge the use of OpenAI Codex and Anthropic Claude for assistance with code development and the preparation of this manuscript. The authors have reviewed and verified the results and take full responsibility for the content of this work.

\newpage
\begin{appendices}
\section{NLO analysis of Model B}
\label{sec:modelB-largeN}
We give here the computation behind Sec.~\ref{subsubsec:modelB_NLO}. In Eqs.~\eqref{eq:RGEsB} the finite-$N$ terms enter only through $1/N_i^2$ and $1/(N_1N_2)$, so there are no corrections of relative order $1/N$. We set $N_1=N_2/\rho$, so that $1/N_1^2=\rho^2/N_2^2$ and $1/(N_1N_2)=\rho/N_2^2$, and expand every coupling as in Eq.~\eqref{eq:coupling_splitting}\footnote{We do not include a correction of order $1/N_2$, since the coefficient of $1/N_2$ vanishes identically in all five equations and a term $X^{(1)}/N_2$ is not sourced.}.

At order $N_2^0$, Eqs.~\eqref{eq:RGEsB} reduce to
Eqs.~(C.69)--(C.73) of Ref. \cite{Bajc:2020gpa}. For
$\tilde\alpha_1^{(0)}=\tilde\alpha_2^{(0)}\equiv\tilde\alpha$ they can be solved
in closed form in terms of $\tilde\alpha$ and $\tilde p\equiv\tilde p^{(0)}$.
With
\begin{equation}
S(\tilde\alpha)\equiv\sqrt{96\tilde\alpha^2-24\tilde\alpha+1},\qquad
R(\tilde\alpha,\tilde p)\equiv -624\tilde\alpha^2+72\tilde\alpha S+48\tilde\alpha-6S-2-16\tilde p^{\,2},
\end{equation}
the branch that contains the benchmark of Ref. \cite{Bajc:2020gpa} is given by
\begin{equation}
\tilde b_1^{(0)}=\tilde b_2^{(0)}=\frac{12\tilde\alpha-1-S}{8} \ ,\qquad
\tilde a_{1,2}^{(0)}=\frac{S}{4}\mp\frac{\sqrt{R}}{8} \ ,
\label{eq:LOsol}
\end{equation} 
where  $\tilde b$ is fixed by the single-trace equation \eqref{eq:ffB-b} (the other root, $(12\tilde\alpha-1+S)/8$, gives complex $\tilde a_i$). The portal equation \eqref{eq:ffB-p} then fixes the average $(\tilde a_1+\tilde a_2)/2=S/4$. Finally, the first of Eqs.~\eqref{eq:RGEsB} fixes the splitting $\tilde a_1-\tilde a_2=-\sqrt R/4$ (the sign being chosen so that sector~1 is the ordered one). These solutions are real  for
$\tilde\alpha\ge(3+\sqrt3)/24$ and $R\ge0$, i.e.\ for
$|\tilde p|\le\tilde p_{\max}(\tilde\alpha)$. For
$\tilde\alpha=(2+\sqrt2)/2$ and $\tilde p=-\tfrac12\sqrt{120(2+\sqrt2)-392}$,
Eq.~\eqref{eq:LOsol} gives $\tilde b_i=\tfrac12$, $\tilde a_1=3\sqrt2-\tfrac12$
and $\tilde a_2=4$, which corresponds to the benchmark of Ref. \cite{Bajc:2020gpa} in our normalisation. Finally, we notice that for $\tilde p=0$ the condition
$R=0$ gives $\tilde\alpha=1.18$, the large-$N_1$ threshold of Table \ref{tab:thr}.

At order $N_2^{-2}$ the equations are linear in the corrections $X^{(2)}$:
\begin{align}
0 &= \big(1+4\tilde a_1+8\tilde b_1-12\tilde\alpha_1\big)\tilde a_1^{(2)}
   + \big(8\tilde a_1+12\tilde b_1\big)\tilde b_1^{(2)}
   + \big(18\tilde\alpha_1-12\tilde a_1\big)\tilde\alpha_1^{(2)}
   + \tilde p\,\tilde p^{(2)}\nonumber
   \\
   & \ \ \ + \rho^2\big(14\tilde a_1^2-12\tilde a_1\tilde b_1+18\tilde b_1^2\big)
   - \tfrac12\tilde p^{\,2} ,
\nonumber\\
0 &= \big(1+4\tilde a_2+8\tilde b_2-12\tilde\alpha_2\big)\tilde a_2^{(2)}
   + \big(8\tilde a_2+12\tilde b_2\big)\tilde b_2^{(2)}
   + \big(18\tilde\alpha_2-12\tilde a_2\big)\tilde\alpha_2^{(2)}
   + \tilde p\,\tilde p^{(2)}
  \nonumber\\
  & \ \ \ + \big(14\tilde a_2^2-12\tilde a_2\tilde b_2+18\tilde b_2^2\big)
   - \tfrac12\rho^2\tilde p^{\,2} ,
\nonumber\\
0 &= \big(1+8\tilde b_1-12\tilde\alpha_1\big)\tilde b_1^{(2)}
   + \big(6\tilde\alpha_1-12\tilde b_1\big)\tilde\alpha_1^{(2)}
   + \rho^2\big(24\tilde a_1\tilde b_1-36\tilde b_1^2\big) ,
\nonumber\\
0 &= \big(1+8\tilde b_2-12\tilde\alpha_2\big)\tilde b_2^{(2)}
   + \big(6\tilde\alpha_2-12\tilde b_2\big)\tilde\alpha_2^{(2)}
   + \big(24\tilde a_2\tilde b_2-36\tilde b_2^2\big) ,
\nonumber\\
0 &= 2\big(\tilde a_1^{(2)}+\tilde a_2^{(2)}\big)
   + 4\big(\tilde b_1^{(2)}+\tilde b_2^{(2)}\big)
   - 6\big(\tilde\alpha_1^{(2)}+\tilde\alpha_2^{(2)}\big)
   + 2\rho^2\big(\tilde a_1-3\tilde b_1\big) + 2\big(\tilde a_2-3\tilde b_2\big)
   + 4\rho\,\tilde p ,
\label{eq:NLOeqs}
\end{align}
where all couplings without a superscript are those of the leading-order
solution \eqref{eq:LOsol}. 

These are five equations for seven corrections, so two of them must be fixed.
Holding both gauge constants fixed, $\tilde\alpha_1^{(2)}=\tilde\alpha_2^{(2)}=0$,
yields no solution to the system. We hence fix $\tilde\alpha_1^{(2)}=\tilde p^{(2)}=0$, so that $\tilde\alpha_1$ and $\tilde p$
are the exact couplings, and solve for $\tilde a_i^{(2)}$, $\tilde b_i^{(2)}$ and
$\tilde\alpha_2^{(2)}$. This means that the existence of a finite-$N$ fixed flow solution requires
$\tilde\alpha_2\neq\tilde\alpha_1$ at order $1/N_2^2$, i.e.\ $N_{f2}/N_2$
slightly different from $N_{f1}/N_1$.

Expanding Eq.~\eqref{eq:muB} in the same way as the couplings, we have
\begin{align}
\bar m^2_{\Sigma_1} &= \bar m^{2\,(0)}_{\Sigma_1}
   + \frac{\bar m^{2\,(2)}_{\Sigma_1}}{N_2^2}
   + \mathcal O\big(N_2^{-4}\big),\nonumber\\
\bar m^{2\,(0)}_{\Sigma_1} &= 2\tilde a_1 + 4\tilde b_1 + \rho\,\tilde p + 6\tilde\alpha_1 ,
\label{eq:m0}\\
\bar m^{2\,(2)}_{\Sigma_1} &= 2\tilde a_1^{(2)} + 4\tilde b_1^{(2)}
   + \rho\,\tilde p^{(2)} + 6\tilde\alpha_1^{(2)}
   + \rho^2\big(2\tilde a_1-6\tilde b_1\big) - \rho\,\tilde p .
\label{eq:m2}
\end{align}
With the solution of Eqs.~\eqref{eq:NLOeqs}, $\bar m^2_{\Sigma_1}$ is an explicit function
of $(\tilde\alpha_1,\tilde p)$ at given $\rho$ and $N_2$, and in Fig. \ref{fig:mu1_B} we show where it becomes negative, so that the model exhibits symmetry non-restoration.

\section{Fixed-flow analysis}\label{app:ff}
The fixed-flow equations $-\hat x=\beta(\hat x,\hat\alpha)$ are five coupled quadratic equations in both models presented in Sec. \ref{sec:models}. This appendix is dedicated to reducing them as far as possible in closed form and studying their structure beyond the perturbative approach of Appendix \ref{sec:modelB-largeN}. We show here the derivation of the general statements in Sec.~\ref{sec:existence}, i.e. the no-go results for small gauge groups and the threshold in $N_1$, the dynamical bound on the size of the heat sink, the linear stability of the solutions, which fixes how many directions must be tuned to reach infinite heat order, and the family of fixed flows and benchmarks of both models.

\subsection{No-go results for small gauge groups and thresholds}\label{app:nogo}
For the smallest order-parameter sectors (for example, the $SU(2)$ doublet and the adjoints of $SU(2)$ and $SU(3)$, for which $\mathrm{Tr}\,\Sigma^4=\tfrac12(\mathrm{Tr}\,\Sigma^2)^2$)
the scalar potential has a single quartic coupling $c$ and the
fixed-flow equation is a quadratic that can be solved by hand. We show here that in all of the three cases this equation has no real positive root for any gauge coupling (hence for any fermion content), so a CAF fixed flow, and with it symmetry non-restoration, is impossible.

To see why, consider a single quartic coupling $c$ with beta function $dc/dt=\beta_c=e_2c^2-e_1\alpha c+e_0\alpha^2$, $e_i>0$. Inserting $c=\hat c/t$, $\alpha=\hat\alpha/t$ in $\beta_c$ and multiplying by $t^2$ gives
\begin{equation}
e_2\hat c^2-(e_1\hat\alpha-1)\hat c+e_0\hat\alpha^2=0 \,.
\end{equation}
Requiring that such a potential is stable means requiring $\hat c>0$. If $e_1\hat\alpha\le1$ the sum of the roots, $(e_1\hat\alpha-1)/e_2$, is non-positive, while their product, $e_0\hat\alpha^2/e_2$, is positive: this means that the above equation has no positive root. If $e_1\hat\alpha>1$, the discriminant obeys
\begin{equation}
\Delta=(e_1\hat\alpha-1)^2-4e_2e_0\hat\alpha^2<e_1^2\hat\alpha^2-4e_2e_0\hat\alpha^2=(e_1^2-4e_2e_0)\hat\alpha^2 \,,
\end{equation}
so $e_1^2<4e_2e_0$ makes $\Delta<0$ for every $\hat\alpha$, whatever the fermion content (which enters only through $\hat\alpha$). That is, the wave-function term $e_1$ is too weak, compared with the geometric mean of the scalar loop $e_2$ and the gauge source $e_0$, to hold the quartic on the gauge coupling.

It remains to check this condition for the three sectors above. We have $(e_2,e_1,e_0)=(22,24,12)$ for the $SU(2)$ triplet, $(32,36,\tfrac{27}{2})$ for the $SU(3)$ octet and $(24,9,\tfrac98)$ for the $SU(2)$ doublet, with $e_1^2-4e_2e_0=-480,\,-432,\,-27$ respectively. All three satisfy $e_1^2<4e_2e_0$, so none admits a CAF fixed flow.

Larger groups, with two independent quartics, no longer reduce to a single quadratic and have to be treated numerically.
For the two-quartic adjoint sector we switch off the portal, $\tilde p=0$, and ask
for which $N_1$ and fermion content a bounded fixed flow exists. In the 't~Hooft
variables of Eq.~\eqref{eq:tHA} the fixed-flow equations read, exactly in $N_1$,
\begin{align}
E_a &\equiv \tilde a + 2\Big(1+\frac{7}{N_1^2}\Big)\tilde a^2
      + 4\Big(2-\frac{3}{N_1^2}\Big)\tilde a\,\tilde b
      + 6\Big(1+\frac{3}{N_1^2}\Big)\tilde b^2
      - 12\,\tilde\alpha_1\tilde a + 9\,\tilde\alpha_1^2 = 0\,, \\
E_b &\equiv \tilde b + \frac{24}{N_1^2}\,\tilde a\,\tilde b
      + 4\Big(1-\frac{9}{N_1^2}\Big)\tilde b^2
      - 12\,\tilde\alpha_1\tilde b + 3\,\tilde\alpha_1^2 = 0\,.
\label{eq:FF-Sigma}
\end{align}
These are two conics in the $(\tilde a,\tilde b)$ plane, so for given
$\tilde\alpha_1$ there are at most four candidate fixed flows.

\begin{figure}[h]
\centering
\includegraphics[width=0.7\textwidth]{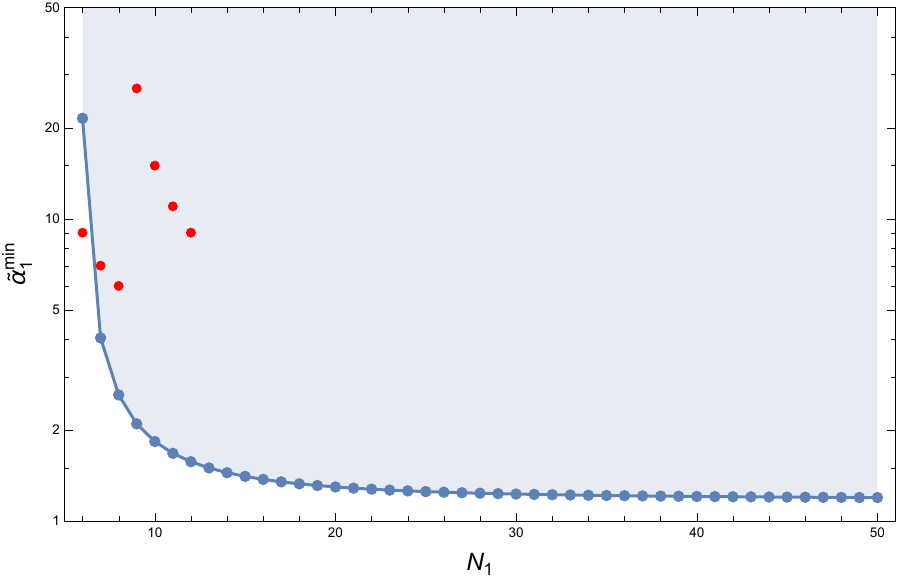}
\caption{Threshold 't~Hooft coupling $\tilde\alpha_1^{\min}$ above which the adjoint
sector at $\tilde p=0$ admits a real, bounded fixed flow, as a function of $N_1$ (blue;
the shaded region lies above the threshold). Red dots: the largest $\tilde\alpha_1$
compatible with asymptotic freedom for $N_f$ Dirac fundamentals,
$\tilde\alpha_1(N_f^{\max})$, for $6\le N_1\le12$. A bounded fixed flow can be reached
only where the red dot lies above the curve, i.e.\ for $7\le N_1\le12$; $N_1=6$ is
excluded, and $N_1=4,5$ admit no threshold. The threshold decreases slowly towards its
large-$N_1$ value $\simeq1.18$.}
\label{fig:thr}
\end{figure}

To decide which of them are acceptable, we first need the boundedness conditions. Writing
$V\supset(\mathrm{Tr}\,\Sigma^2)^2\,(a+b\,r)$ with
$r=\mathrm{Tr}\,\Sigma^4/(\mathrm{Tr}\,\Sigma^2)^2$, the ratio $r$ for a traceless
Hermitian $N_1\times N_1$ matrix lies in the interval $[r_{\min},r_{\max}]$, whose extrema are those in Eq. \eqref{eq:rvac}. Since $V$ is linear in $r$, boundedness from below amounts to
\begin{equation}
\tilde a+N_1 r_{\min}\,\tilde b>0\,,\qquad \tilde a+N_1 r_{\max}\,\tilde b>0\,.
\end{equation}
With these conditions at hand, for each $N_1$ we look for the smallest $\tilde\alpha_1$ at
which a real solution of Eq.~\eqref{eq:FF-Sigma} satisfying both conditions exists, scanning $\tilde\alpha_1\in[10^{-2},10^{8}]$. The resulting threshold $\tilde\alpha_1^{\min}(N_1)$ is shown in Fig.~\ref{fig:thr}.

Since a scan cannot reach arbitrarily large couplings, we study the large-$\tilde \alpha_1$ region analytically. In the $\tilde \alpha_1\to\infty$ limit, the above fixed-flow equations become
\begin{equation}
E_a(y_a,y_b;1)-y_a=0\,,\qquad E_b(y_a,y_b;1)-y_b=0\,,
\end{equation}
where we set $\tilde a=\tilde\alpha_1 y_a$,
$\tilde b=\tilde\alpha_1 y_b$. For $N_1=4,5$ this system has no bounded real root. Together with the scan, no bounded fixed flow exists for any $\tilde\alpha_1$ for these $N_1$ values\footnote{Since the fermions enter only through
$\tilde\alpha_1$, these groups are excluded for any fermion content.}.

For $N_1\ge6$ a threshold exists, and whether it can be reached depends on the fermions. With $N_f$ Dirac fundamentals,
\begin{equation}
\beta_0=\frac{7N_1}{2}-\frac{2N_f}{3}\,,\qquad
\tilde\alpha_1=\frac{N_1}{2\beta_0}=\frac{3N_1}{21N_1-4N_f}\,.
\end{equation}
Asymptotic freedom, $\beta_0>0$, requires
$N_f\le N_f^{\max}=\lceil 21N_1/4\rceil-1$, which caps $\tilde\alpha_1$ at
$\tilde\alpha_1(N_f^{\max})$. The admissible fermion contents are hence those with
$\tilde\alpha_1(N_f)\ge\tilde\alpha_1^{\min}(N_1)$, listed in
Table~\ref{tab:thr}.

Finally, we check whether these admissible solutions can break the symmetry. Every admissible solution has
$\tilde a>0$ and $\tilde b>0$. All three terms of Eq.~\eqref{eq:muA} that remain at $\tilde p=0$ are then positive, and
\begin{equation}
\bar m_\Sigma^2\Big|_{\tilde p=0}
=2\Big(1+\frac{1}{N_1^2}\Big)\tilde a+2\Big(2-\frac{3}{N_1^2}\Big)\tilde b
+6\,\tilde\alpha_1\;\ge\;9.87\,\tilde\alpha_1\,,\qquad 6\le N_1\le 12\,,
\end{equation}
showing that without the portal the symmetry is always restored.

\subsection{The dynamical heat-sink bound}\label{app:sink}
The size of the heat sink can be bounded before solving its own equations. We derive Eq.~(\ref{eq:n2bound}) for Model~A; Model~B is treated at the end. On the fixed flow, $a=\hat a/t$, $b=\hat b/t$, $p=\hat p/t$ and $\alpha_1=\hat\alpha_1/t$. Inserting these in Eq.~(\ref{eq:mTA}) and using $\bar m^2=24t\,m^2/(16\pi^2T^2)$, the thermal mass of $\Sigma$ splits into the part generated by its own sector and the portal part,
\begin{equation}
\bar m_\Sigma^2=\bar m^2_{\Sigma,\rm self}+n_{\rm sink}\hat p\,,\qquad \bar m^2_{\Sigma,\rm self}=2(N_1^2+1)\hat a+\tfrac{2(2N_1^2-3)}{N_1}\hat b+6N_1\hat\alpha_1\,,
\end{equation}
with $n_{\rm sink}=2N\NN$ the number of real components of the heat sink. The self part contains no portal coupling. Of its three ingredients, $\hat\alpha_1=1/(2\beta_{0,1})$ depends only on the field content of $SU(N_1)$, while $\hat a$ and $\hat b$ solve the fixed-flow equations $-\hat b=\beta_b$ and $-\hat a=\beta_a$ of Eq.~(\ref{eq:beta1}),
\begin{align}
-\hat b&=24\hat a\hat b+\tfrac{4(N_1^2-9)}{N_1}\hat b^2-12N_1\hat\alpha_1\hat b+3N_1\hat\alpha_1^2\,, \label{eq:RGE_A_1}\\
-\hat a&=2(N_1^2+7)\hat a^2+\tfrac{4(2N_1^2-3)}{N_1}\hat a\hat b+\tfrac{6(N_1^2+3)}{N_1^2}\hat b^2-12N_1\hat\alpha_1\hat a+9\hat\alpha_1^2+\tfrac12n_{\rm sink}\hat p^2\,.\label{eq:RGE_A_2}
\end{align}
The heat sink enters these two equations only through the source $\tfrac12n_{\rm sink}\hat p^2$: $\beta_b$ has no portal term, $\beta_a$ has no term linear in $p$, and the couplings $u$, $v$ of the heat sink do not appear. For given $N_1$, $\hat\alpha_1$ and $n_{\rm sink}\hat p^2$ the two equations therefore determine $\hat a$ and $\hat b$, and with them $\bar m^2_{\Sigma,\rm self}$. The first equation is linear in $\hat a$, allowing us to solve as
\begin{equation*}
\hat a=-\frac{\tfrac{4(N_1^2-9)}{N_1}\hat b^2+(1-12N_1\hat\alpha_1)\hat b+3N_1\hat\alpha_1^2}{24\,\hat b}\, \ ,
\end{equation*}
which inserted in the second leaves one equation for $\hat b$, of which only the roots with a potential bounded from below will be kept.

The self part is positive, as discussed for Eq.~(\ref{eq:avg}). The condition $\bar m_\Sigma^2<0$ therefore requires $\hat p<0$ and
\begin{equation*}
n_{\rm sink}|\hat p|>\bar m^2_{\Sigma,\rm self}\,.
\end{equation*}
Both sides are positive. Squaring and writing $n_{\rm sink}^2\hat p^2=n_{\rm sink}\,(n_{\rm sink}\hat p^2)$ gives
\begin{equation*}
n_{\rm sink}>\frac{\big(\bar m^2_{\Sigma,\rm self}\big)^2}{n_{\rm sink}\hat p^2}\,,
\end{equation*}
whose right-hand side depends on the heat sink only through $n_{\rm sink}\hat p^2$. The value of $n_{\rm sink}\hat p^2$ on a fixed flow is set by the equations of $p$ and of the heat sink, which have not been used. Whatever this value is, the inequality must hold, and therefore
\begin{equation}\label{eq:n2boundapp}
n_{\rm sink}>\min\ \frac{\big(\bar m^2_{\Sigma,\rm self}\big)^2}{n_{\rm sink}\hat p^2}\,,
\end{equation}
the minimum running over the values of $n_{\rm sink}\hat p^2$ for which equations \eqref{eq:RGE_A_1} and \eqref{eq:RGE_A_2} above have a bounded solution. This is Eq.~(\ref{eq:n2bound}). The ratio diverges at small $n_{\rm sink}\hat p^2$, where the self part tends to its value at $\hat p=0$, and $n_{\rm sink}\hat p^2$ cannot exceed the value beyond which the two equations have no real solution, since the positive source in $\beta_a$ is only compensated by the term $-12N_1\hat\alpha_1\hat a$. The minimum is therefore reached in between, and it depends only on $(N_1,\tilde\alpha_1)$. 

In Model~B the same steps hold with $(a,b)\to(a_1,b_1)$ and
$n_{\rm sink}=N_2^2-1$. By Eq.~(\ref{eq:beta1B}) the source in $\beta_{a_1}$ is
$\tfrac12(N_2^2-1)\hat p^2$, and by Eq.~(\ref{eq:mTB}) the portal part of
$\bar m^2_{\Sigma_1}$ is $(N_2^2-1)\hat p$. Both depend on $\hat p$ only through $s\equiv n_{\rm sink}\hat p^2$, so
the bound is the same function of $(N_1,\tilde\alpha_1)$ in both models (for example, it requires
$N_2\ge66$ for $N_1=9$ and $N_2\ge70$ for $N_1=10$).

The bound is necessary but not sufficient. A solution also requires that
(i) the heat sink's own fixed flow exists under the source
$\tfrac12(N_1^2-1)\hat p^2$ that the portal feeds into it,
(ii) the root of Eq.~(\ref{eq:ffB-p}) lies inside the range of $\hat p$ where
$\bar m_\Sigma^2<0$, which is narrow when $n_{\rm sink}$ is close to the bound, and (iii) the full potential, including the portal, is bounded from below. With the discrete values $\hat\alpha_2=1/(2\beta_{0,2})$ these
are first met in Model~B at $N_2=70$ for $N_1=9$ ($N_2=74$ for $N_1=10$).

\subsection{Linear stability}\label{app:stab}
The fixed flow is one trajectory; how many trajectories share its ultraviolet behaviour is decided by linearising around it in the variables that are constant on it. With $x=\hat x(\tau)/t$ and $\tau=\ln t$, the chain rule gives $dx/dt=(d\hat x/d\tau)(d\tau/dt)/t-\hat x/t^2=(d\hat x/d\tau-\hat x)/t^2$, while $\beta(\hat x/t,\hat\alpha/t)=\beta(\hat x,\hat\alpha)/t^2$ because every term is quadratic; hence
\begin{equation}
\frac{d\hat x}{d\tau}=\hat x+\beta(\hat x,\hat\alpha)\equiv F(\hat x)\,,
\end{equation}
whose zeros are the fixed flows. Linearising, $\hat x=\hat x_*+\delta\hat x$ gives $d\,\delta\hat x/d\tau=J\,\delta\hat x$ with $J=\partial F/\partial\hat x$, so along an eigenvector with eigenvalue $\kappa$, $\delta\hat x\propto e^{\kappa\tau}=t^{\kappa}$: directions with $\kappa<0$ decay toward the ultraviolet (free parameters of the UV-complete theory), directions with $\kappa>0$ grow and must be tuned to zero.

\subsection{Benchmarks, stability and the family of fixed flows}\label{app:family}
\begin{table}[!htbp]
\centering\scriptsize
\setlength{\tabcolsep}{2.5pt}
\begin{tabular}{lcccc}
\toprule
 & $SU(9)$ Model~A & $SU(10)$ Model~A & $SU(9)$ Model~B & $SU(10)$ Model~B\\
\midrule
gauge group & $SU(9){\times}SU(57)$ & $SU(10){\times}SU(56)$ & $SU(9){\times}SU(74)$ & $SU(10){\times}SU(89)$\\
heat sink & $\NN=43$ fund. & $\NN=46$ fund. & adjoint & adjoint\\
$n_{\rm sink}$ (real) & 4902 & 5152 & 5475 & 7920\\
$(N_{f1},N_{f2})$ & $(47,302)$ & $(52,296)$ & $(47,386)$ & $(52,461)$\\
$(\tilde\alpha_1,\tilde\alpha_2)$ & $(27,57)$ & $(15,84)$ & $(27,\tfrac{111}{5})$ & $(15,\tfrac{267}{25})$\\
$\tilde a$ & $60.369$ & $33.848$ & $49.251$ & $38.515$\\
$\tilde b$ & $7.8940$ & $4.3541$ & $7.7911$ & $4.3894$\\
$\tilde u$ or $\tilde a_2$ & $29.460$ & $40.278$ & $69.756$ & $23.101$\\
$\tilde v$ or $\tilde b_2$ & $8.7075$ & $12.951$ & $6.1464$ & $2.9697$\\
$\tilde p$ & $-29.831$ & $-17.422$ & $-37.042$ & $-22.067$\\
\midrule
$\bar m_\Sigma^2$ & $-12.97$ & $-1.323$ & $-12.20$ & $-11.28$\\
$\bar m^2_{\rm sink}$, $\bar m^2_{\rm sink,eff}$ & $344.6$, $344.1$ & $504.0$, $504.0$ & $292.9$, $292.4$ & $119.7$, $119.4$\\
$p^2/(4q_1q_2)$ & $0.0849$ & $0.0373$ & $0.0787$ & $0.1088$\\
$\Tr\Sigma^2/T^2$ & $0.319$ & $0.072$ & $0.359$ & $0.548$\\
ordered phase & $S(U(5){\times}U(4))$ & $S(U(5){\times}U(5))$ & $S(U(5){\times}U(4))$ & $S(U(5){\times}U(5))$\\
$\kappa<0$ & $-254,-219,-79$ & $-314,-142,-47$ & $-258,-216,-84$ & $-140,-103,-44$\\
$\kappa>0$ & $12.1,\,90.6$ & $5.7,\,52.2$ & $7.2,\,97.8$ & $5.0,\,50.7$\\
\bottomrule
\end{tabular}
\caption{Fixed-flow data of the benchmarks. The $SU(9)$ and $SU(10)$ benchmarks of Model~A are those of Table~\ref{tab:bench}; those of Model~B have the same $\Sigma$ sector and are used for comparison in Sec.~\ref{sec:defects}. Fixed-flow couplings are in the variables of Eqs.~(\ref{eq:tHA}) and (\ref{eq:tHB}), rounded to five significant digits; the residuals of the fixed-flow equations at the unrounded values are below $4\times10^{-14}$. $\bar m^2$ are the dimensionless thermal masses, $m^2=16\pi^2T^2\bar m^2/(24t)$; $\bar m^2_{\rm sink,eff}$ includes the tree-level shift of the heat-sink mass by the condensate. $\kappa$ are the eigenvalues of the flow linearised around the fixed flow (Appendix~\ref{app:stab}).}
\label{tab:benchfull}
\end{table}
Linearising $d\hat x/d\tau=\hat x+\beta(\hat x,\hat\alpha)\equiv F(\hat x)$ (which follows from $dx/dt=\beta$ by the chain rule with $x=\hat x(\tau)/t$, $\tau=\ln t$) gives $\delta\hat x\propto t^\kappa$ along the eigenvectors of $J=\partial F/\partial\hat x$. The eigenvalues for the four benchmarks are in Table~\ref{tab:benchfull}; the two most negative ones are the directions of $\hat b$ and of the heat-sink quartic, and the smallest positive one is the slow unstable direction that governs the departure from the fixed flow at finite $t$. The full set of real fixed flows of the two $SU(9)$ benchmarks is as follows, where IHO marks the fixed flow with infinite heat order.
\begin{center}\footnotesize\setlength{\tabcolsep}{4pt}
\begin{tabular}{lccc}
\toprule
 & $(\tilde a,\tilde b,\tilde u,\tilde v,\tilde p)$ or $(\tilde a_1,\tilde b_1,\tilde a_2,\tilde b_2,\tilde p)$ & $\bar m_\Sigma^2$ & signs of $\kappa$\\
\midrule
Model~A & $(60.37,7.894,29.46,8.707,-29.83)$ & $-12.97$ & $(-,-,-,+,+)$ IHO\\
 & $(38.94,7.699,16.7,8.70,0)$ & $+271$ & $(-,-,-,-,-)$ fully attractive\\
 & $(38.94,7.699,38.0,8.71,0)$ & $+271$ & $(-,-,-,-,+)$\\
 & $(78.80,8.071,16.7,8.70,0)$ & $+353$ & $(-,-,-,-,+)$\\
 & $(78.80,8.071,38.0,8.71,0)$ & $+353$ & $(-,-,+,+,+)$\\
 & $(60.17,7.892,29.4,8.71,+29.9)$ & $+643$ & $(-,-,-,+,+)$\\
\midrule
Model~B & $(49.25,7.791,69.76,6.146,-37.04)$ & $-12.20$ & $(-,-,-,+,+)$ IHO\\
 & $(38.94,7.699,29.6,6.14,0)$ & $+271$ & $(-,-,-,-,-)$ fully attractive\\
 & $(38.94,7.699,78.3,6.15,0)$ & $+271$ & $(-,-,-,-,+)$\\
 & $(78.80,8.071,29.6,6.14,0)$ & $+353$ & $(-,-,-,-,+)$\\
 & $(78.80,8.071,78.3,6.15,0)$ & $+353$ & $(-,-,+,+,+)$\\
 & $(48.60,7.785,70.1,6.15,+36.2)$ & $+588$ & $(-,-,-,+,+)$\\
\bottomrule
\end{tabular}
\end{center}
The two models have the same six-fold structure, with identical $\tilde p=0$ adjoint pairs (which depend on $(N_1,\tilde\alpha_1)$ only). A generic CAF trajectory approaches the fully attractive fixed flow and restores the symmetry; infinite heat order requires tuning two combinations of the low-energy quartics. The same counting holds for the two $SU(10)$ benchmarks. In Model~B a numerical search over $(N_2,N_{f2})$ gives the smallest adjoint heat sink with infinite heat order at $(N_2,N_{f2})=(106,535)$ for $N_1=7$ ($N_{f1}=36$), $(84,425)$ for $N_1=8$ ($N_{f1}=41$), $(70,365)$ for $N_1=9$ ($N_{f1}=47$) and $(74,384)$ for $N_1=10$ ($N_{f1}=52$). In every solution found $\tilde b_1>0$, so the ordered phase is that of Sec.~\ref{sec:breaking}, and the heat sink has $\bar m^2_{\Sigma_2}>0$.

\end{appendices}

{\small
\bibliographystyle{Adjoint_IHO/unsrt-arxiv}
\bibliography{Adjoint_IHO/Adjoint_IHO_GOLD}
}

\end{document}